\pdfoutput=1
\documentclass[conference]{IEEEtran}

\ifCLASSINFOpdf
\else
\fi

\usepackage{tikz}
\usepackage{amsmath}
\usepackage{hyperref}
\usepackage{xcolor}
\usepackage{amssymb}%
\usepackage{pifont}%
\usepackage{tabularx}
\usepackage{color}
\usepackage{xspace}
\usepackage{multirow}
\usepackage[linesnumbered,ruled,vlined]{algorithm2e}
\usepackage{booktabs}
\usepackage{graphicx}
\usepackage{subcaption}
\usepackage{amsmath}
\usepackage{threeparttable}

\usepackage{enumitem}

\usepackage{xurl}
\usepackage{url}                %

\definecolor{gray}{rgb}{0.4,0.4,0.4}
\definecolor{darkblue}{rgb}{0.0,0.0,0.6}
\definecolor{cyan}{rgb}{0.0,0.6,0.6}

\newcommand{\ourwork}{\textsf{Claris}\xspace}

\newcommand{\bsub}[1]{\vspace{1pt} \noindent \textbf{#1}}

\usepackage{tcolorbox}
\tcbuselibrary{listings}
\usepackage{pifont}
\usepackage{xcolor}

\usepackage{colortbl}

\usepackage{tikz}

\newcommand{\fcircle}{%
  \tikz[baseline=-0.6ex]\fill (0,0) circle (0.75ex);}

\newcommand{\hcircle}{%
  \tikz[baseline=-0.6ex]{
    \draw[line width=0.4pt] (0,0) circle (0.75ex);
    \fill (0,0) -- (90:0.75ex) arc[start angle=90,end angle=270,radius=0.75ex] -- cycle;
  }}

\begin{document}

\title{When Firmware Analysis Gets Taint Wrong: LLM-Guided Taint Analysis of IoT Source Code}

\author{
\IEEEauthorblockN{Zhenhao Tian\IEEEauthorrefmark{1},
Jingwei Feng\IEEEauthorrefmark{1},
Jianwei Zhuge\IEEEauthorrefmark{1},
Hetian Shi\IEEEauthorrefmark{1},
Jingqin Lin\IEEEauthorrefmark{1},
Shuai Wang\IEEEauthorrefmark{2},
Yi He\IEEEauthorrefmark{3}}
\IEEEauthorblockA{\IEEEauthorrefmark{1}Tsinghua University\\
\{tian-zh24@mails.tsinghua.edu.cn, empire258700@gmail.com, zhugejw@tsinghua.edu.cn,\\
shiht18@tsinghua.org.cn, jingqinlin7@gmail.com\}}
\IEEEauthorblockA{\IEEEauthorrefmark{2}The Hong Kong University of Science and Technology\\
shuaiw@cse.ust.hk}
\IEEEauthorblockA{\IEEEauthorrefmark{3}Wuhan University\\
heyi-es@whu.edu.cn}
}

\maketitle

\IEEEpeerreviewmaketitle

\begin{abstract}

IoT devices are widely deployed and expose network-facing services, making firmware vulnerabilities security-critical.
While static taint analysis is commonly used for detecting such vulnerabilities, existing IoT analysis tools primarily operate on firmware binaries. As a result, the semantic gap in binary-level analysis hinders the precise recovery of sources reachable from externally exposed services and accurate reasoning about source-to-sink flows, leading to both missed vulnerabilities and excessive false positives.

To improve this, we revisit IoT vulnerability discovery from a source-code perspective and present \ourwork{}, an agentic framework that shifts detection left into the vendors' development phase. It leverages Large Language Models (LLMs) to resolve hard-to-model semantics—such as complex data structures, boundary-related constraints, and project-specific sanitization logic—and converts them into checkable constraints. To improve precision while preserving recall, \ourwork{} introduces two novel mechanisms: (1) backward constraint analysis to verify whether candidate sources are externally reachable, and (2) an LLM-agent-based symbolic verification engine to validate whether candidate taint paths are feasible.

We evaluate \ourwork{} on 36 real-world firmware codebases (spanning 5 vendors and 6 device types) against state-of-the-art research prototypes (e.g., SaTC, FirmAgent), industrial tools (e.g., Semgrep, CodeQL), and frontier LLMs (e.g., Claude-Opus-4.7, Codex-5.5). On a manually validated subset, \ourwork{} identifies 707 of 762 ground-truth sources (92.8\% recall, 92.9\% precision), whereas the best traditional baseline recovers only 349 sources with 35.3\% precision, improving the F1 score by 53.0\%. Furthermore, \ourwork{} confirms 167 real vulnerabilities with 90.3\% precision, substantially outperforming baselines (e.g., FirmAgent: 47, OctopusTaint: 28) and SOTA LLMs (e.g., Claude-Opus-4.7: 16, Codex-5.5: 19). Finally, \ourwork{} discovers 132 previously unknown vulnerabilities (38 assigned CVEs), demonstrating strong real-world vulnerability discovery capability.

\end{abstract}

\section{Introduction}

Internet-of-Things (IoT) devices, including routers, IP cameras, smart homes, and industrial controllers, have become deeply integrated into modern environments~\cite{iot_num_1, iot_num_2}. However, their firmware security remains a persistent concern.
These devices typically expose network services to the local area network (LAN), such as web management interfaces and protocol handlers.
Attackers who obtain a foothold in the local network, for example through a compromised host, a malicious insider, or a rogue wireless client, can directly access these vulnerable services and exploit vulnerabilities in them~\cite{iot_intrusion_1, iot_intrusion_2, iot_intrusion_3}. These vulnerabilities often follow a taint-style pattern, where attacker-controlled inputs (e.g., HTTP requests) reach security-sensitive sinks and trigger attacks such as command injection and buffer overflows, leading to full device compromise.
Detecting these vulnerabilities and helping vendors mitigate them promptly is therefore critical to securing IoT devices.

Both dynamic~\cite{rw_fuzz_1_Liu0LZLLF24, rw_fuzz_2_labrador, rw_fuzz_3_mgptfuzz, firmagent, rw_fuzz_5_firmae} and static analysis approaches~\cite{rw_taint_1_satc, rw_taint_2_mango, rw_taint_3_lara, rw_taint_4_liva, emtaint} have been proposed to detect taint-style vulnerabilities in IoT firmware.
Dynamic analysis, particularly fuzzing, can reveal concrete exploitable bugs, but it is often limited by low code coverage. In IoT settings, it additionally requires device-specific hardware or emulation environments, which restricts its applicability to only a small set of devices.
Therefore, static taint analysis is a practical approach to identifying IoT firmware vulnerabilities by first identifying source APIs (e.g., \texttt{websGetVar}) and then tracking data flows to sensitive sinks that may trigger security-critical operations (e.g., \texttt{system}). Numerous IoT taint analysis approaches, including HermeScan~\cite{hermescan}, OctopusTaint~\cite{OctopusTaint}, EMTaint~\cite{emtaint}, and LARA~\cite{rw_taint_3_lara}, have been developed. However, these works mainly target firmware binaries and share two common limitations. First, their taint source identification depends heavily on frontend-backend string correlations, making them less effective for services such as DHCP that lack stable string cues (shown in \autoref{fig:mov1}). Second, they often suffer from imprecise propagation and incomplete semantic modeling, leading to excessive false positives and thereby substantially increasing the cost of manual validation.

To understand the root causes of false reports in existing approaches~\cite{hermescan, OctopusTaint, emtaint,firmagent, rw_llm_2_iris,codeql2026, claude_code_security, codex_security, bridge}, we conduct an empirical study by examining the results of prior works against a manually curated ground-truth dataset built from vendor-released IoT firmware source code.
Our study shows that many false positives and false negatives stem from imprecise source modeling and taint analysis.
Due to the semantic gap in binaries, existing tools~\cite{firmagent, hermescan, emtaint} often miss valid remotely reachable sources, especially when source-handling logic is hidden, indirectly registered, or decoupled from stable frontend-visible strings.
Moreover, they~\cite{OctopusTaint, codeql2026,hermescan} also generate spurious reports due to over-approximate taint propagation and inadequate modeling of sanitization semantics, value overwrites, and memory range constraints.
These findings highlight a key obstacle for binary-level analysis: many semantic facts required for precise source-to-sink reasoning are explicit in source code but difficult to recover reliably from binaries.
Motivated by this observation, we explore a source-code-level taint analysis approach that enables IoT vendors to shift vulnerability detection left into the firmware development phase.
In contrast to prior binary-level studies targeting post-release third-party auditing, our work focuses on pre-release auditing by vendors with source access.

Effectively leveraging source-level semantics for IoT taint analysis is non-trivial. Existing C/C++ source code analysis frameworks such as SVF~\cite{svf}, CodeQL~\cite{codeql2026}, and Semgrep~\cite{semgrep} offer extensible analysis primitives, but adapting them to IoT firmware still requires substantial manual effort to define domain-specific sources, sinks, propagation rules, and sanitization logic. Conversely, LLM-powered static-analysis approaches~\cite{rw_llm_2_iris, llmdfa} reduce the need for hand-written specifications, but they are not yet reliable enough for precise taint analysis. Their reasoning may be incomplete under limited context~\cite{terminal_bench}, and hallucinations~\cite{llm_hall_1} may introduce incorrect rules or unsupported findings.
To this end, we propose \ourwork{}
(\textbf{C}onstraint-guided
\textbf{L}LM-\textbf{A}gent
\textbf{R}easoning for
\textbf{I}oT
\textbf{S}ources), a framework for vulnerability discovery in
IoT source code.
\ourwork{} employs LLM agents to derive project-specific taint
specifications and invokes CodeQL~\cite{codeql2026} for structured
taint analysis.
To improve the reliability of LLM agents, \ourwork{} incorporates two key designs. First, \textit{Backward Constraint Analysis} identifies valid source APIs by backward-slicing candidate sources and retaining only those reachable from external entry points, such as web-handler registrations or socket-based input loops. Second, \textit{LLM-Agent-Based Symbolic Verification} reduces false positives by validating whether a taint path is externally reachable.
It employs LLM agents to translate path constraints into Z3 formulas and checks their satisfiability to determine whether the path conditions are feasible.
Together, these approaches improve precision while preserving recall.

To demonstrate the effectiveness of \ourwork{}, we evaluate it on 36 real-world IoT firmware codebases from 5 vendors and 6 device types.
We divide them into two datasets: Dataset-GT, which consists of 7 manually validated firmware samples with curated ground truth for source identification and vulnerability validation, and Dataset-New, which contains 29 additional samples for discovering previously unknown vulnerabilities.
On Dataset-GT, \ourwork{} identifies 707 of 762 ground-truth sources, achieving 92.8\% recall and 92.9\% precision. It substantially outperforms \emph{SaTC}~\cite{rw_taint_1_satc}, \emph{HermeScan}~\cite{hermescan}, and \emph{Bridge}~\cite{bridge}, which identify 126, 177, and 349 sources, achieving recalls of 16.5\%, 23.2\%, and 45.8\%, respectively.
Compared with LLM-agent baselines, \ourwork{} also achieves a better recall--precision balance: \emph{Claude Code with Claude-Opus-4.7} and \emph{Codex with GPT-5.5} identify 414 and 404 sources, respectively, but with lower precision.
For vulnerability discovery, \ourwork{} reports 185 alerts, of which 167 are confirmed as real vulnerabilities, achieving a precision of 90.3\%. In comparison, the strongest baseline, \emph{FirmAgent}~\cite{firmagent}, confirms 47 vulnerabilities with a precision of 51.1\%.
Across the remaining baselines, the number of confirmed vulnerabilities ranges from only 8 to 45, including 31 for \emph{HermeScan}~\cite{hermescan}, 28 for \emph{OctopusTaint}~\cite{OctopusTaint}, 45 for \emph{Semgrep}~\cite{semgrep}, 16 for \emph{Claude Code}~\cite{claude_code_security}, and 19 for \emph{Codex}~\cite{codex_security}.
Notably, \ourwork{} achieves these gains with a cost-efficient model configuration, requiring only 29.4 minutes and \$1.9 per firmware sample on average.
On Dataset-New, \ourwork{} discovers 132 previously unknown vulnerabilities, 38 of which have been assigned CVE IDs, whereas existing approaches detect only 47 of them.

Our contributions are as follows:

\begin{itemize}

    \item We present the first source-level study of false positives in IoT firmware vulnerability detection, revealing the common failure modes of existing IoT taint-analysis approaches. Our approach is also the first in the IoT firmware domain to support vulnerability detection in non-Web services.

    \item We design and implement \ourwork{}, a constraint-guided LLM-agent framework that resolves hard-to-model IoT source-code semantics and validates candidate taint paths through symbolic verification.

   \item We evaluate \ourwork{} and show that, using only cost-efficient LLMs, it outperforms state-of-the-art IoT analyzers, commercial tools, and LLM agents (e.g., Claude Code~\cite{claude_code_security}, Codex~\cite{codex_security})  powered by frontier models (e.g., Claude-4.7-opus, GPT-5.5).

\end{itemize}

\section{Background and Problem Statement}

\subsection{Taint-Style Vulnerabilities in IoT Devices}

Many IoT devices~\cite{rw_taint_1_satc}, such as routers, IP cameras, and smart home gateways, are network-connected embedded systems that continuously expose web management interfaces and other network-facing services~\cite{lan_services} (e.g., DHCP) within a local area network (LAN).

\begin{figure}[t]
    \centering
    \includegraphics[width=\columnwidth]{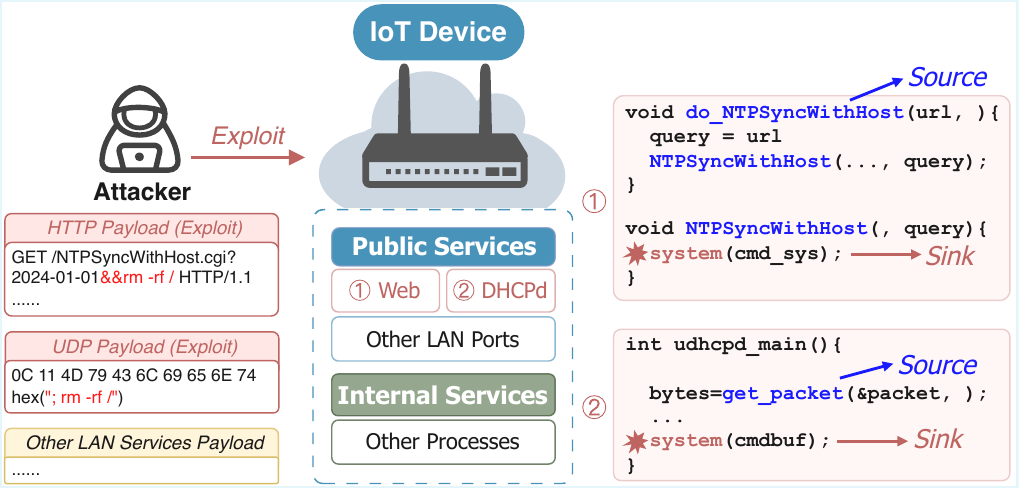}
    \caption{Typical attacks in IoT devices.}
    \label{fig:mov1}
\end{figure}

\noindent \textbf{Threat Model.}
As shown in \autoref{fig:mov1}, we follow prior works~\cite{rw_taint_1_satc, rw_taint_2_mango, firmagent} and consider a common IoT threat model in which attackers are located within the same local area network (LAN) as the target device, without requiring physical access. Such attackers may analyze exposed services (e.g., the management website or DHCP service) and send crafted network requests to trigger vulnerable request-processing logic in the firmware, thereby compromising the device.

\noindent \textbf{Taint-Style Vulnerabilities.}
By sending malicious network requests, attackers can manipulate the input processed by exposed services. Such flaws, commonly referred to as \textit{taint-style vulnerabilities}, arise when attacker-controlled input flows from network-facing sources (e.g., packet receivers or HTTP GET/POST parameters~\cite{rw_taint_3_lara}) to security-sensitive sinks (e.g., \texttt{system} or \texttt{strcpy}) without adequate validation or sanitization.
Exploiting such vulnerabilities can lead to command injection, XSS, or memory corruption, potentially enabling remote code execution, privilege escalation, or unauthorized access.

\subsection{Existing IoT Vulnerability Detection Approaches and Their Limitations}

To detect taint-style vulnerabilities in IoT devices, prior works have explored both dynamic fuzzing~\cite{firmagent, rw_fuzz_6_firmafl, rw_fuzz_1_Liu0LZLLF24, rw_fuzz_2_labrador, rw_fuzz_3_mgptfuzz} and static analysis~\cite{rw_taint_1_satc, rw_taint_2_mango, rw_taint_3_lara, rw_taint_4_liva, OctopusTaint}.

\bsub{Dynamic fuzzing} approaches provide high precision by validating vulnerabilities through concrete executions, but they suffer from limited scalability.
They typically rely on QEMU-based firmware rehosting and emulation, which succeeds for only a small fraction of real-world firmware images, e.g., 2,841 out of 7,140 samples~\cite{rw_fuzz_5_firmae, rw_fuzz_4_Firmadyne, greenhouse}.
Moreover, their effectiveness is largely bounded by code and state coverage: many IoT vulnerabilities reside in hidden interfaces, state-dependent logic, or multi-step protocol interactions that are difficult to reach through fuzzing.
Consequently, large portions of vulnerable code may remain unexplored, leading to substantial false negatives~\cite{zerofuzzer, rw_fuzz_7_emfuzz, rw_fuzz_6_firmafl, rw_ruzz_9_srfuzzer, rw_fuzz_2_labrador}.

\bsub{Static taint analysis} is a more practical solution for large-scale IoT vulnerability discovery as it can analyze firmware images without requiring physical devices or emulated execution environments.
It models untrusted inputs as sources and tracks their propagation to security-sensitive sinks, thereby uncovering potentially exploitable data flows triggered by attacker-controlled inputs.
Despite substantial progress~\cite{OctopusTaint}, existing IoT taint-analysis approaches still face two key limitations.
First, they primarily focus on web interfaces and provide limited support for other network-facing services, such as RPC, UPnP, MQTT, and proprietary protocols. They may miss valid input sources that originate from socket listeners, protocol parsers, or hidden backend handlers without explicit frontend string keys.
Second, they often generate excessive false positives~\cite{rw_taint_1_satc,hermescan, emtaint, OctopusTaint, firmagent} due to inadequate modeling of data-flow semantics and constraints.

\section{Motivating \ourwork}

\subsection{Failure Modes of Existing IoT Taint Analysis Tools: A Source-Code Perspective}

To understand why existing IoT taint-analysis tools produce excessive false negatives and false positives, we revisit their results on open-source IoT firmware codebases through a source-level examination.
Using our manually curated ground-truth dataset (see \S~\ref{sec:eva_setup}), we further analyze the root causes of these incorrect results and identify four systematic flaws: incomplete source identification, imprecise taint-flow reasoning, missing constraint modeling, and insufficient report deduplication (see \autoref{tab:error_taxonomy_examples}).

\subsubsection{Missing and Unreachable Sources}
\begin{figure}[t]
\centering
\includegraphics[width=\columnwidth]{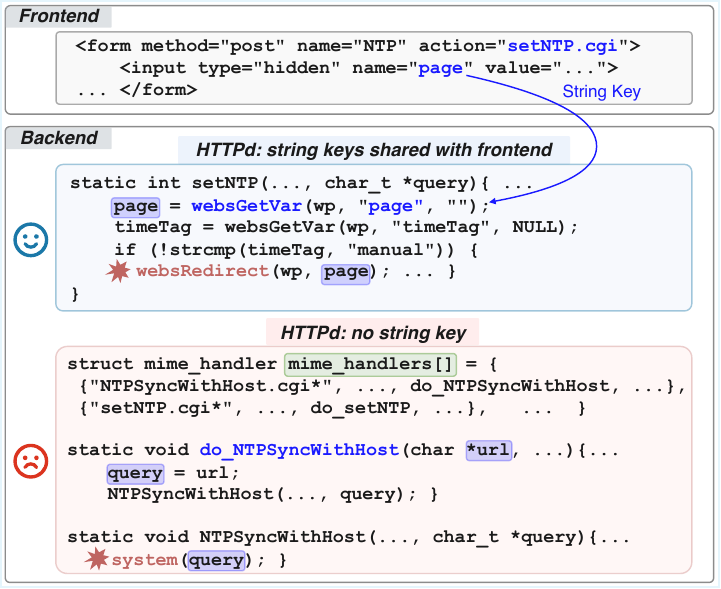}
\caption{Source inputs with and without string keys.}
\label{fig:non-string-source}
\end{figure}

As summarized in \autoref{tab:capability_coverage}, existing works largely identify sources through shared strings between the web frontend and backend (e.g., LARA~\cite{rw_taint_3_lara} and SaTC~\cite{rw_taint_1_satc}), with only limited support for non-string sources such as NVRAM-related inputs~\cite{rw_taint_2_mango}.
However, this support does not generalize to many IoT input channels.
For example, non-web protocols such as DHCP and UPnP, shown in \autoref{fig:mov1}, rely on socket-based communication and provide no frontend string identifiers.
Even within web services, some handlers do not expose explicit shared strings, as shown in \autoref{fig:non-string-source}. Consequently, existing approaches miss many valid input sources, leading to false negatives.

Furthermore, not all potential sources are remotely reachable. In IoT backend servers, only handlers registered in dispatch tables (e.g., \texttt{mime\_handlers} in \autoref{fig:non-string-source}) can be triggered by remote requests. Existing tools have limited support for source-reachability reasoning and mainly rely on web-specific evidence such as frontend-backend correlations. Consequently, they may overlook backend registration semantics and misclassify unreachable handlers as remotely triggerable, leading to false positives.

\subsubsection{Path Infeasibility and Fragile Taint Flows}
\begin{figure}[t]
\centering
\includegraphics[width=\columnwidth]{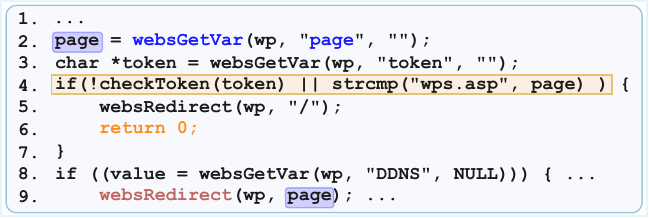}
\caption{An example of infeasible taint propagation.}
\label{fig:code_case_1}
\end{figure}

After identifying input sources, it is essential to precisely track whether tainted data can reach security-sensitive sinks. Existing tools often propagate taint across assignments, branches, and function calls without validating path feasibility. This allows taint to flow along infeasible paths, such as those guarded by conflicting branch conditions or unsatisfied predicates (see \autoref{fig:code_case_1}), leading to false positives.

Also, existing tools may miss real taint flows due to limited support for wrappers, pointers, structure fields, IPC, and state-dependent logic. Such limitations can break taint tracking along feasible execution paths and lead to false negatives. For example, as shown in \autoref{fig:path_fp}, taint flows from \texttt{req->client\_stream} to \texttt{req->request\_uri} and then to \texttt{sprintf}; missing pointer-based inter-procedural propagation would fail to capture this real path.

\subsubsection{Missing Semantic Constraints}
\begin{figure}[t]
\centering
\includegraphics[width=\columnwidth]{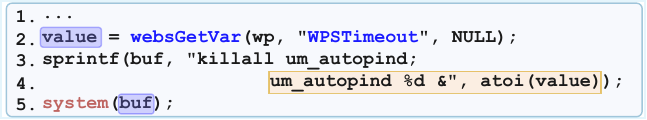}
\caption{An example of sanitizer/format semantics.}
\label{fig:code_case_2}
\end{figure}

Existing tools often model taint propagation syntactically while ignoring semantic constraints needed to determine exploitability at the sink. First, many tools~\cite{rw_taint_1_satc, hermescan, OctopusTaint, emtaint, rw_llm_2_iris, codex_security, claude_code_security, codeql2026} fail to model project-specific sanitizer or format semantics (see \autoref{fig:code_case_2}).
Inputs may be filtered, normalized, bounded, or embedded into restricted templates before reaching sensitive operations, making the reported flow non-exploitable.
Second, limited flow and field sensitivity may cause stale taint information to persist. If a tainted variable or structure field is overwritten with trusted data before reaching the sink, existing tools may still preserve its taint status, falsely linking the sink to attacker-controlled input.
Finally, existing tools frequently fail to capture source length constraints, often treating memory copy operations as unbounded and potentially exploitable. However, as illustrated in \autoref{fig:path_fp}, real-world input lengths are often constrained by protocol specifications, parser checks, buffer capacities, or bounded APIs. Ignoring these constraints can lead to infeasible overflow reports and a high false-positive rate.

\subsubsection{Duplicate Reports from Redundant Flows}
Existing tools often report the same vulnerability multiple times when semantically equivalent taint flows reach the same sink through minor control-flow variations or repeated wrapper call sites. Although HermeScan~\cite{hermescan} performs CFG-level path deduplication, this strategy is too coarse for CodeQL’s fine-grained source-level taint tracking over program expressions and variables, and may overlook differences in data dependencies, sanitization, or sink constraints. Without finer-grained path deduplication, redundant reports can substantially increase manual triage effort. For instance, SaTC~\cite{rw_taint_1_satc} may generate more than ten alerts for a single vulnerability.

\subsection{Shift-Left Source Analysis with LLMs}

Existing IoT vulnerability-detection tools primarily target publicly available firmware images and analyze them at the binary level using reverse-engineering frameworks such as angr~\cite{angr} and IDA Pro~\cite{ida}.
However, compilation and stripping remove critical program semantics, such as variable and function names, types, struct layouts, and API abstractions.
Binary analyzers must therefore recover handler registrations, flow- and field-sensitive propagation, and validation logic from low-level memory operations, making semantic reconstruction complex, fragile, and prone to imprecision.

A natural way to avoid this problem is to analyze firmware source code, which retains the semantic context needed to analyze data flows and constraints.
However, traditional source-level tools still require labor-intensive specifications, such as CodeQL queries~\cite{codeql2026} or SVF passes~\cite{svf}, to model IoT-specific sources, sinks, propagation rules, and library behavior.
Recent advances in LLMs offer a new opportunity: LLMs can leverage identifiers, type declarations, comments, and control structures to infer project-specific semantics with substantially less manual effort.
This motivates a \textit{shift-left} approach that enables vendors to perform precise source-level analysis and identify firmware vulnerabilities early in development, before firmware images are released~\cite{patch_1, patch_2}.
Moreover, source-level analysis provides detailed data flows, thereby facilitating vulnerability validation.

\begin{table}[t]
\centering
\caption{Capabilities of existing tools.}
\label{tab:capability_coverage}
\resizebox{\columnwidth}{!}{%
\begin{tabular}{lcccccc}
\hline
\multirow{2}{*}{\textbf{Approaches}}
& \multicolumn{2}{c}{\textbf{Source Identifying}}
& \multicolumn{3}{c}{\textbf{Taint Analysis}}
& \textbf{Report} \\ \cline{2-7}
& \textbf{Non-Str.}
& \textbf{Reach.}
& \textbf{Flow}
& \textbf{San.}
& \textbf{Range}
& \textbf{Dedup.} \\ \hline

FirmAgent~\cite{firmagent}
& & \hcircle & \hcircle & & & \\

\rowcolor{gray!14}
HermeScan~\cite{hermescan}
& & \hcircle & & & & \fcircle \\

Bridge~\cite{bridge}
& & \hcircle & \hcircle & & & \\

\rowcolor{gray!14}
OctopusTaint~\cite{OctopusTaint}
& \hcircle & & & \hcircle & & \\

EMTaint~\cite{emtaint}
& & & & & \hcircle & \\

\rowcolor{gray!14}
IRIS~\cite{rw_llm_2_iris}
& \hcircle & & & \hcircle & & \hcircle \\

LLM Agents~\cite{claude_code_security,codex_security}
& \hcircle & & \hcircle & \hcircle & & \\

\rowcolor{gray!14}
CodeQL~\cite{codeql2026}
& {\small\textendash}
& {\small\textendash}
& & & & \hcircle \\ \hline
\end{tabular}%
}
\begin{minipage}{0.97\columnwidth}
\footnotesize
\fcircle: support;\quad
\hcircle: partial support;\quad
blank: unsupported;\quad
{\small\textendash}: N/A.
Non-Str.: non-string source;
Reach.: source reachability;
Flow: taint-flow feasibility;
San.: sanitizer/format modeling;
Range: value/length constraints;
Dedup.: duplicate removal.
\end{minipage}
\end{table}

\begin{figure*}[t]
    \centering
    \includegraphics[width=0.9\textwidth]{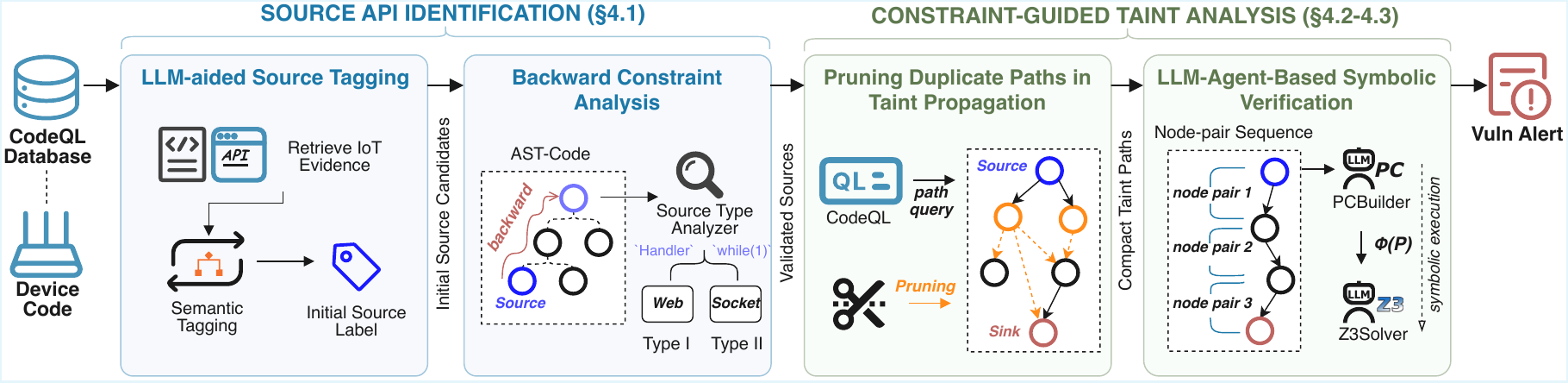}
    \caption{Overview of \ourwork{}.}
    \label{fig:overview}
\end{figure*}

\subsection{Reliability Challenges}
To make shift-left vulnerability detection practical, reports must be accurate enough to support triage, minimize validation effort, and reduce patching friction.
LLM-assisted static taint analysis is promising because LLMs can infer project-specific security semantics, while static analysis provides systematic source-to-sink tracking~\cite{llmdfa, rw_llm_4_llmxcpg}. However, making this combination reliable in IoT firmware presents two key challenges:

\bsub{Interprocedural reasoning failures.}
IoT firmware often routes inputs through complex, multi-layered abstractions, such as callbacks, dispatch tables, wrapper functions, and project-specific libraries.
Tracking these flows requires consistent reasoning across deep call chains and multiple source files.
However, even state-of-the-art LLM agents (e.g., Claude Code~\cite{claude_code_security}, Codex~\cite{codex_security}) are constrained by bounded context windows and imperfect long-range attention~\cite{terminal_bench,cybergym}.
Consequently, they may drop intermediate propagation steps, conflate similarly named variables, or lose field-sensitive relationships across function boundaries.
Such unguided exploration limits both precision and recall.

\bsub{Semantic hallucinations.}
Precise detection requires not only finding a source-to-sink flow, but also validating path feasibility and evaluating sanitization or validation constraints.
However, LLMs lack rigorous semantic guarantees and may hallucinate program semantics~\cite{llm_hall_1, llm_hall_2}: they may overestimate the effectiveness of custom checks, ignore implicit constraints, or incorrectly treat infeasible paths as exploitable.
Such semantic misinterpretations directly lead to false positives and false negatives.

\section{\ourwork Design}

\autoref{fig:overview} presents \ourwork{}, an LLM-agent framework for precise vulnerability detection in IoT firmware source code.
\ourwork{} combines LLM-based semantic inference with program-analysis-backed constraints validation to ground reasoning over heterogeneous firmware code in explicit program facts.
This design can effectively address the two aforementioned reliability challenges through structured interprocedural reasoning over program facts and explicit constraint checking of inferred semantics.
To this end, \ourwork{} uses CodeQL~\cite{codeql2026} to derive call relations, dataflow facts, and taint paths for interprocedural analysis, and employs SMT-based~\cite{z3} constraint solving to validate inferred source reachability and taint-path feasibility.
Given a firmware codebase, \ourwork{} first builds a CodeQL database~\cite{codeql2026}, which supports API extraction, reachability analysis, and taint tracking.
\ourwork{} then proceeds in two phases.

In the \emph{Source API Identification} phase, \ourwork{} identifies APIs that may introduce externally controlled data into the program.
Starting from APIs extracted by CodeQL, it applies LLM-aided backward slicing to inspect their implementations and usage contexts and infer whether they may serve as taint sources.
To eliminate spurious candidates, \ourwork{} then performs backward constraint analysis to check whether each candidate is reachable from an external entry point, such as a web-handler registration site or a socket-based input loop.

In the \emph{Constraint-Guided Taint Analysis} phase, \ourwork{} tracks how validated sources propagate to security-sensitive sinks while filtering infeasible reports.
\ourwork{} first leverages LLM-generated CodeQL taint queries to extract candidate source-to-sink paths.
It then prunes equivalent paths to the same sink and retains only representative traces for verification.
Paths are equivalent if they share the same normalized external input, sink call, and sink argument.
For each remaining path, \ourwork{} uses LLM agents to summarize local code semantics into symbolic constraints and invokes an SMT solver to check whether the resulting path condition is satisfiable.
If a feasible path to a sink exists, \ourwork{} reports the corresponding sink as potentially exploitable without repeatedly verifying redundant paths.

\subsection{Precise Source API Identification with Backward Constraint Analysis}

Since simply matching frontend-shared strings is insufficient to identify all source APIs, \ourwork{} adopts a multi-layer screening strategy to examine all internal firmware APIs. It first identifies potential source APIs and then verifies whether they are externally reachable from network inputs (e.g., web handlers and socket listeners).

\subsubsection{Phase-I: Identifying Potential Sources}
\begin{figure}[t]
\centering
\includegraphics[width=3.2in]{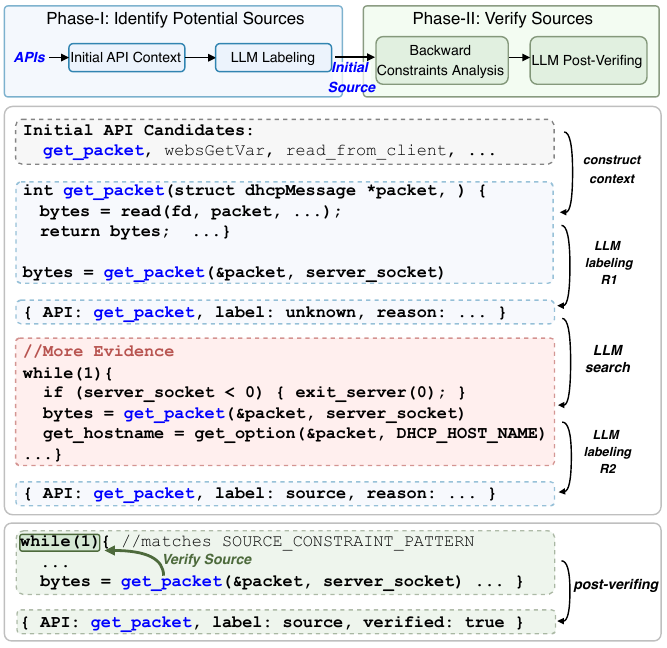}
\caption{The source API identification approach in \ourwork.}
\label{fig_tagging_workflow}
\end{figure}

\ourwork{} first enumerates concrete function definitions from the CodeQL database and constructs an initial context for each API. It then uses LLM agents to identify real source APIs from the initial candidates based on their usage context. As shown in \autoref{fig_tagging_workflow}, this procedure consists of two steps:

\noindent\textbf{Initial API Context Construction.}
For each concrete API enumerated by CodeQL, \ourwork{} constructs an initial context from its function signature, implementation, and direct callsites. The signature exposes potential external-input carriers, including request objects or handler parameters, as well as descriptor-buffer pairs used for packet reception. The function body reveals how data is propagated through these carriers, such as accessing request fields, forwarding handler parameters, or reading data through \texttt{read}, \texttt{recv}, and firmware-specific wrappers. The callsites provide concrete arguments and downstream usage, helping distinguish external network inputs from local file or configuration reads.
For example, in \autoref{fig_tagging_workflow}, the body of \texttt{get\_packet} shows that \texttt{read(fd, packet, ...)} writes data obtained through \texttt{fd} into the packet buffer. Its callsite, \texttt{get\_packet(\&packet, server\_socket)}, further establishes that \texttt{fd} receives a server-side socket descriptor, while the return value records the number of bytes read.

\noindent\textbf{LLM-Augmented Source Labeling.}
After constructing the initial API contexts, \ourwork{} employs LLM agents to determine whether these functions may serve as potential sources based on their semantics. Starting from the initial context, the agent either outputs a final labeling decision or requests additional evidence. In the latter case, \ourwork{} iteratively expands the context with more callsite information and the implementation details of related functions. Based on the expanded context, the agent produces a source label with a textual rationale identifying the supporting program facts.
For example, while the body of \texttt{get\_packet} may only indicate that it reads bytes into a packet buffer, its callsite context can further reveal socket-based reception and subsequent packet parsing. Likewise, callsites of functions such as \texttt{websGetVar} can expose how frontend-controlled inputs propagate into internal logic. This iterative evidence expansion allows the LLM to reason over caller-side behavior, such as registration, dispatch, wrappers, and parameter passing, instead of making a one-shot decision from incomplete context.
For each API, \ourwork{} performs semantic labeling using its constructed program context and natural-language descriptions of common source behaviors. By jointly considering parameter types, input-reading operations, and callsite evidence, \ourwork{} can recognize packet-input routines with similar semantics even when their names or syntactic structures differ.

\subsubsection{Phase-II: Validating the Reachability of Sources}
\label{sec:backward_constraint}

\begin{algorithm}[t]
\small
\LinesNumbered
\KwIn{$\mathit{S}$, APIs identified as sources by LLM; \\
\hspace*{2.9em}$\mathit{d}$, root directory of source code}
\KwOut{$\mathit{R}$, APIs with verified source constraint patterns}

\SetKwData{WebHandler}{WebHandler}
\SetKwData{LoopListener}{LoopListener}
\SetKwData{Empty}{$\emptyset$}

$\mathit{W} \leftarrow \Empty$;
$\mathit{L} \leftarrow \Empty$;
$\mathit{R} \leftarrow \Empty$;

\ForEach{$\mathit{s}_i \in \mathit{S}$}{

  $\mathit{C} \leftarrow
  \big(
    \text{ASTGrepSearch}(\mathit{s}_i,\mathit{d})
    \cup
    \text{GrepSearch}
    (\mathit{s}_i,\mathit{d},\{\texttt{*.c},\texttt{*.h}\})
  \big)
  \setminus
  \{\mathit{c}\mid\text{isFuncDef}(\mathit{c})\}$\;

  \ForEach{$\mathit{c} \in \mathit{C}$}{

    $\mathit{f}_p \leftarrow
    \text{findEnclosingFunc}(\mathit{c})$\;

    $\mathcal{T} \leftarrow
    \text{genAST}(
      \text{cleanCode}(
        \text{extractFunc}(\mathit{f}_p)),
      \mathit{c})$\;

    $\mathit{P} \leftarrow \Empty$\;

    \While{$(\mathit{n} \leftarrow
      \text{nextNode}(\mathcal{T})) \neq \Empty$}{

      \If{$
        \text{matchReg}(\mathit{n},\mathit{c})
        \lor
        \big(
          \text{matchStruct}(\mathit{n})
          \land
          \text{hasPtr}(\mathit{n},\mathit{s}_i)
        \big)
      $}{
        $\mathit{P} \leftarrow
        \mathit{P} \cup \{\WebHandler\}$\;
      }

      \If{$\text{matchLoop}(\mathit{n},\mathit{c})$}{

        $\mathit{B}_{loop} \leftarrow
        \text{getLoopBody}(\mathit{n})$\;

        \If{$
          \text{isInfinite}(\mathit{n})
          \land
          \big(
            \text{hasNetOp}(\mathit{B}_{loop})
            \lor
            \neg\text{hasExit}(\mathit{B}_{loop})
          \big)
        $}{
          $\mathit{P} \leftarrow
          \mathit{P} \cup \{\LoopListener\}$\;
        }
      }
    }

    \If{$\WebHandler \in \mathit{P}$}{
      $\mathit{W} \leftarrow
      \mathit{W} \cup
      \left\{
        \left\langle
          \mathit{s}_i,
          \mathit{c},
          \mathit{f}_p,
          \WebHandler
        \right\rangle
      \right\}$\;
    }

    \ElseIf{$
      \LoopListener \in \mathit{P}
      \land
      \text{matchSocketInput}
      (\mathit{s}_i,\mathit{c},\mathit{f}_p)
    $}{
      $\mathit{L} \leftarrow
      \mathit{L} \cup
      \left\{
        \left\langle
          \mathit{s}_i,
          \mathit{c},
          \mathit{f}_p,
          \LoopListener
        \right\rangle
      \right\}$\;
    }
  }
}

$\mathit{R} \leftarrow
\left\{
  \mathit{s}_i
  \;\middle|\;
  \exists
  \left\langle
    \mathit{s}_i,
    \mathit{c},
    \mathit{f}_p,
    \tau
  \right\rangle
  \in
  \mathit{W}\cup\mathit{L}
\right\}$\;

\Return{$\mathit{R}$}\;
\caption{Backward Constraint Analysis}
\label{alg:upstream}
\end{algorithm}

We design a backward constraint analysis to verify whether previously identified sources are reachable from external network inputs. The analysis traces input-handling code through backward slicing and uses LLMs to determine whether the traced sources are valid based on their semantics. Specifically, we identify two source patterns:

\noindent\textbf{Pattern I — Web Handler Registration.}
This source type captures functions registered as handlers for external requests. In many IoT web frameworks, such handlers are stored in dispatch tables.
For example, as shown in \autoref{fig:non-string-source}, \texttt{do\_NTPSyncWithHost} is registered to handle requests matching \texttt{NTPSyncWithHost.cgi*}.
These handlers bind request identifiers, such as URIs, to backend functions, which are later selected and invoked through function pointer arrays or linked lists. However, not all registered handlers are reachable in practice. Some are defined in the code but are never triggered by external inputs, making them invalid sources.

This pattern is challenging for traditional string-based source identification because handlers are often invoked indirectly through function pointers in C. As a result, taint analysis may lose the call chain and fail to determine whether a registered handler is actually reachable from user-controlled input. To address this issue, \ourwork{} adopts backward constraint analysis to examine the registration and dispatch process and filter out uninvoked handlers, retaining only those that can be dynamically triggered as valid sources.

\noindent\textbf{Pattern II — Socket-Loop-Based Input.}
This source type covers routines that receive external packets through socket descriptors. \ourwork{} characterizes such routines using two general semantic cues. First, the function signature contains a descriptor-like parameter together with a writable buffer or structured output object. Second, the function implementation reads data from the descriptor into that object, either directly or through a wrapper function. Such reads commonly appear in long-running structures such as \texttt{while (1)} or \texttt{for (;;)} loops, which provide additional evidence of continuous request handling. The callsite context further determines whether the concrete descriptor belongs to a server-side receiving socket. For example, on the \texttt{TRENDNET TEW800MB} device, the packet-reading routine in \texttt{udhcpd} receives a server-side socket descriptor and processes incoming DHCP requests, whereas \texttt{udhcpc} does not expose a corresponding server-side input interface. Therefore, only the \texttt{udhcpd} routine is considered a valid source.
Across the studied IoT firmware, sources outside the two patterns are rare and categorized as Others.

As shown in Algorithm~\ref{alg:upstream}, \ourwork{} performs backward constraint analysis on all identified source APIs \(\mathit{S}\) and maintains three sets: \(\mathit{W}\) for web-handler patterns, \(\mathit{L}\) for loop-listening patterns, and \(\mathit{R}\) for validated sources.
For each \(\mathit{s}_i \in \mathit{S}\), \ourwork{} collects callsites and filters out irrelevant matches such as function definitions. It then strips comments and string literals, constructs an AST, and traverses it to extract source-related patterns.
For each candidate, \textsc{MatchReg} identifies high-confidence Web-handler registrations, such as function pointers stored in \texttt{mime\_handlers[]} tables. For Type-II sources, \textsc{MatchSocketInput} checks whether the candidate receives data from a server-side descriptor into a writable object, while \textsc{MatchLoop} determines whether its callsite occurs in a long-running \texttt{while (1)} or \texttt{for (;;)} service loop.
These predicates are implemented using regular-expression matching and lightweight callsite argument tracing.
Beyond the common structures summarized in Algorithm~\ref{alg:upstream}, \ourwork{} uses few-shot-prompted LLM reasoning over the surrounding context to recognize semantically equivalent but noncanonical patterns. Such cases occur only rarely in our evaluated firmware, but this fallback improves robustness.

\subsection{Taint Analysis and Path Pruning}
\ourwork{} uses CodeQL to perform variable-level taint analysis and identify source-to-sink data-flow paths over AST-based program representations. Compared with prior CFG-based approaches  (e.g., angr-based approaches such as SaTC~\cite{rw_taint_1_satc} and Mango~\cite{rw_taint_2_mango}), this design provides finer-grained tracking of variable uses, function calls, and indirect propagations that are common in IoT firmware.
Starting from the externally reachable sources identified in \S~\ref{sec:backward_constraint}, \ourwork{} uses LLMs to generate vulnerability-specific CodeQL taint queries. Each query targets one vulnerability type by specifying its security-sensitive sinks and common propagation patterns. In IoT firmware, these sink and propagation patterns are usually similar across services, so they can be captured with a small set of manually validated rules.
\begin{figure}[t]
\centering
\includegraphics[width=3.1in]{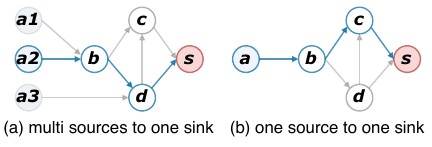}
\caption{Pruning taint path at first reachable path.}
\label{fig:path_merge}
\end{figure}
Executing these queries yields an initial set of candidate taint paths. Each raw taint path is represented as
\[
P: s_0 \rightarrow n_1 \rightarrow n_2 \rightarrow \dots \rightarrow s_k,
\]
where \(s_0\) is a source, \(s_k\) is a security-sensitive sink, and each intermediate node \(n_i\) denotes a variable, function call, or propagation operation. The raw results include all candidate paths reported by CodeQL, including cases where multiple sources reach the same sink or where a single source reaches the same sink through multiple propagation chains. As shown in \autoref{fig:path_merge}, such path multiplicity is common in practice.

To reduce redundant reports, \ourwork{} performs sink-level path pruning by grouping all reported paths by their sink \(s_k\) and normalizing adjacent source nodes that correspond to equivalent external inputs into a single abstract source. The resulting paths are then processed in shortest-first order for symbolic verification, and \ourwork{} stops once the first feasible path in a sink group is confirmed. This design is motivated by the observation that, for most IoT vulnerabilities, different paths reaching the same sink usually reflect the same underlying vulnerability: although they may originate from different external inputs or follow different propagation chains, their security impact is determined by the shared sink operation. Therefore, one feasible path is sufficient for sink-level validation. Patching the shared downstream region before the sink can then address all duplicate vulnerable paths in the group.

\subsection{LLM-Agent-Based Symbolic Verification}

Not every CodeQL-reported taint path corresponds to a real vulnerability. Some paths are infeasible under program constraints, and others cannot be triggered by external network inputs. Such unvalidated paths are a major source of false positives in firmware taint analysis~\cite{hermescan,OctopusTaint,rw_taint_3_lara,rw_taint_1_satc, firmagent}, especially when sanitization logic, input formats, or path conditions are not precisely modeled.
To address this issue, \ourwork{} introduces an LLM-agent-based symbolic verification stage to determine whether each retained candidate path is both feasible and externally triggerable.

\begin{figure}[t]
\centering
\includegraphics[width=3.32in]{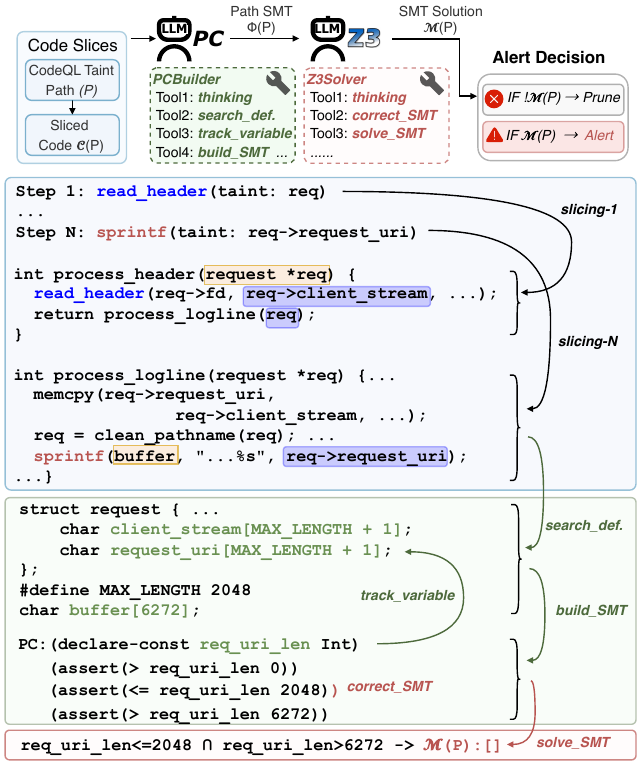}
\caption{LLM-agent-based symbolic verification in \ourwork{}.}
\label{fig:path_fp}
\end{figure}

As shown in \autoref{fig:path_fp}, for each compact path \(P\), \ourwork{} derives a sliced program representation \(\mathcal{C}(P)\) that preserves only statements relevant to path feasibility. It then employs two agents. The PCBuilder Agent incrementally extracts path constraints from \(\mathcal{C}(P)\), while the Z3Solver Agent validates these constraints and determines whether the path should be retained for subsequent analysis.

\noindent\textbf{1) PCBuilder Agent.}
Given a candidate taint path \(P\), \ourwork{} first converts it into a sliced representation \(\mathcal{C}(P)\) and organizes it as an ordered sequence of adjacent node pairs
\[
\Pi(P)=\langle (\ell_1,\ell_2),(\ell_2,\ell_3),\dots,(\ell_{n-1},\ell_n)\rangle,
\]
where each \(\ell_i\) denotes a CodeQL path location with its file, line, column, and enclosing function. The slice preserves the reported path nodes and only the local context relevant to feasibility, including assignments, branch conditions, argument passing, return propagation, and sanitizer-related statements, while discarding irrelevant code.
To constrain the context window, PCBuilder interprets \(\mathcal{C}(P)\) incrementally: it analyzes same-function node pairs first and defers cross-function transitions to later subagent rounds.

\textbf{Constraint Construction.}
As shown in \autoref{fig:path_fp}, PCBuilder incrementally
constructs path constraints from adjacent node pairs rather than
translating every statement along the path.
For each node pair, \texttt{search\_def} resolves definitions and
callees related to the propagated value, while
\texttt{track\_variable} follows its assignments, def-use
relations, and interprocedural dependencies.
The recovered facts correspond to the recurring program
semantics summarized in
\autoref{tab:error_taxonomy_examples}, including branch and
authorization conditions for path reachability (T1), value
propagation across wrapper calls (T2), sanitizer postconditions
and the corresponding exploit conditions (T3), value overwrites
and range constraints (T4), and buffer or copy-length bounds
(T5).
The \texttt{build\_SMT} tool encodes these facts as local SMT-LIB~\cite{z3}
declarations and assertions, which are incrementally conjoined
with constraints extracted from preceding node pairs.
For example, along the path from
\texttt{req->client\_stream} to
\texttt{req->request\_uri} and then to \texttt{sprintf},
the array declaration
\texttt{request\_uri[MAX\_LENGTH+1]} yields
\texttt{req\_uri\_len <= 2048}, whereas triggering an overflow
at the sink requires \texttt{req\_uri\_len > 6272}.
Their conjunction is unsatisfiable, allowing \ourwork{} to prune
this infeasible report.

To improve efficiency, PCBuilder performs early pruning and stops when the path becomes unreachable. If the sink operand is inferred to be non-user-controllable, e.g., due to constant replacement, initialization, or sanitization, the path is marked benign. Likewise, if newly introduced variables depend only on non-tainted or harmless values, further propagation is pruned. This definition-aware reasoning removes many false positives before invoking the Z3Solver.

\noindent\textbf{2) Z3Solver Agent.}
For each path that survives PCBuilder pruning, \ourwork{} invokes a dedicated \emph{Z3Solver} agent to validate the accumulated symbolic constraints~\cite{sym_1, sym_2}. Let \(\Phi_i(P)\) denote the constraint set accumulated up to propagation step \(i\). Rather than checking feasibility only at the end, Z3Solver incrementally checks whether
\[
\exists \mathcal{M}\;.\;\mathcal{M}\models \Phi_i(P),
\]
and prunes the path as soon as any prefix becomes unsatisfiable.
As shown in \autoref{fig:path_fp}, Z3Solver mainly performs two actions: \texttt{correct\_SMT}, which repairs or normalizes imperfect SMT constraints produced during path construction, and \texttt{solve\_SMT}, which invokes Z3~\cite{z3} to determine whether the current path remains feasible.
\texttt{correct\_SMT} only works on erroneous constraints to fix minor SMT-LIB
issues such as missing declarations or inconsistent symbolic names, and marks
unrepaired constraints as unverifiable.
If the constraint set \(\Phi(P)\) is satisfiable, Z3Solver returns a model
\[
\mathcal{M}(P)=\{x_1\mapsto v_1,x_2\mapsto v_2,\dots,x_k\mapsto v_k\},
\]
indicating that the path is feasible and can trigger the reported vulnerability. Otherwise, the path is discarded as a false positive. If direct SMT solving fails due to parser or formatting issues, Z3Solver falls back to lightweight LLM-assisted constraint correction, preventing valid candidates from being discarded solely because of malformed solver inputs.
In addition, \ourwork{} uses lightweight LLM-based reasoning for the few
indirect calls and direct field aliases, which mainly occur in
Web-handler dispatch. These source-level cases are typically
simple and are handled effectively by the agent; complex
pointer and cross-function aliases require heavyweight
analyses such as Mango~\cite{rw_taint_2_mango}.

\section{Implementation}

We prototype \ourwork{} in 10,515 lines of Python and 55 lines of CodeQL~\cite{codeql2026}, including query and library modules. It is built on the CodeQL command-line toolchain (v2.23.8) with custom C/C++ queries over the \texttt{codeql/cpp-all} pack, and uses \texttt{ast-grep}~\cite{astgrep} for LLM-based code retrieval. The LLM components are implemented in Python through unified OpenAI-compatible~\cite{openai} and LiteLLM-backed~\cite{litellm} wrappers. In the current implementation, \texttt{qwen3-235b-a22b}~\cite{qwen} is used for source labeling, while \texttt{gpt-5}~\cite{openai} is used for path-constraint generation and constraint solving, with a default temperature of 0.5 to balance semantic flexibility and output stability~\cite{llm_temperature}. To reduce overhead, \ourwork{} introduces several lightweight optimizations, including in-memory caching of global function metadata, checkpointing of prior source-labeling results, and function deduplication before LLM invocation.
Currently, \ourwork{} can detect various taint-style vulnerabilities in IoT firmware, including command injection, buffer overflows, format-string vulnerabilities, cross-site scripting, open redirects, file-operation abuse, and memory-corruption bugs.
To facilitate downstream analysis, \ourwork{} can automatically generate detailed vulnerability reports.

\section{Evaluation}
\label{sec:evaluation}

We evaluate \ourwork{} through the following questions:

\noindent \textbf{RQ1:} How does \ourwork{} compare against state-of-the-art tools?\\
\noindent \textbf{RQ2:} How effective is each component of \ourwork{}?\\
\noindent \textbf{RQ3:} Can \ourwork{} discover unknown vulnerabilities in IoT firmware?\\
\noindent \textbf{RQ4:} What is the practical cost of \ourwork{}?

\subsection{Evaluation Setup}
\label{sec:eva_setup}

We evaluate \ourwork{} on a diverse set of real-world IoT firmware with vendor-released source code. To ensure a fair comparison with binary-only baselines, we directly compile the source code into firmware binaries, guaranteeing an exact source-to-binary correspondence.
All experiments are conducted on a Linux server equipped with an Intel Xeon Gold 6226R CPU and 502GB of RAM, running Ubuntu 20.04 LTS.

\noindent\textbf{Dataset.}
Since exhaustively enumerating all vulnerabilities in real-world firmware is infeasible, we construct exhaustive ground truth only for source identification. For vulnerability discovery, we collect the alerts produced by all evaluated tools. For each alert, we construct a proof-of-concept (PoC) input based on the generated report and manually set up a local validation environment for the affected firmware or component to reproduce the vulnerability. Accordingly, following prior evaluation practice~\cite{bridge, firmagent, hermescan}, we focus on successfully reproduced vulnerabilities, alert precision, and validation burden rather than absolute vulnerability recall.
As shown in \autoref{tab:dataset_overview}, our benchmark spans 5 major
vendors and 6 device types, covering devices commonly used in existing IoT
vulnerability detection studies~\cite{rw_taint_1_satc,firmagent}. We divide the benchmark into two subsets:
\emph{Dataset-GT} contains seven firmware samples focusing on diverse network services (e.g., \texttt{httpd}, \texttt{boa}, \texttt{webs}, \texttt{upnpd}, and \texttt{udhcpd}). To provide rigorous ground truth, three experts independently cross-validated all externally reachable web-handler and socket-based input sources.
\emph{Dataset-New} includes 29 firmware codebases without ground truth, which
are used to evaluate large-scale unknown vulnerability discovery.

\begin{table}[t]
\centering
\scriptsize
\setlength{\tabcolsep}{3.5pt}
\renewcommand{\arraystretch}{1.12}
\caption{Evaluation datasets.}
\label{tab:dataset_overview}
\resizebox{\columnwidth}{!}{
\begin{tabular}{clp{2.5cm}ll}
\toprule

\multicolumn{5}{c}{\textbf{Dataset-GT (with manually checked ground truth)}} \\
\midrule
\textbf{ID} & \textbf{Vendor} & \textbf{Firmware} & \textbf{Type} & \textbf{Mapped Binaries} \\
\midrule
S1 & NETGEAR  & R9000\_V1.0.4.26 & Router & httpd, udhcpd, ntpclient \\
S2 & D-LINK   & DIR605\_B1V202WWB03 & Router & httpd, udhcpd, dnrd \\
S3 & ASUS     & RT\_AC68U\_V3.0.0.4.386 & Router & httpd, upnpd, odhcp6c \\
S4 & ASUS     & DSL\_AC750\_V1.1.2.3\_960 & Modem & boa, udhcpd, miniupnpd \\
S5 & TRENDNET & TEW800MB\_V1.0.1.0 & Bridge & httpd, udhcpd \\
S6 & TRENDNET & TEW\_820AP\_V1\_1.01B01 & AP & web, udhcpd \\
S7 & EDIMAX   & BR\_6208AC\_V2\_1.02 & AP & webs, udhcpd, lld2d \\
\midrule
\multicolumn{5}{c}{\textbf{Dataset-New (without ground truth)}} \\
\midrule
\multicolumn{2}{l}{\textbf{\#Vendors:} 5} & \textbf{\#Types:} 6 & \multicolumn{2}{l}{\textbf{\#Samples:} 29} \\
\bottomrule
\end{tabular}
}
\end{table}

\begin{table*}[t]
\centering
\small
\setlength{\tabcolsep}{4pt}
\renewcommand{\arraystretch}{1.15}
\caption{Source identification results on Dataset-GT. Type I/II: web-handler/socket sources. Format: \textit{correct (I+II) / total reported}.}
\label{tab:source_compare}
\resizebox{\textwidth}{!}{
\begin{tabular}{ccccccccccc}
\toprule
\textbf{ID} &
\textbf{LOC} &
\textbf{\#Funcs} &
\textbf{Source Type} &
\textbf{Ground Truth} &
\textbf{SaTC} &
\textbf{HermeScan} &
\textbf{Bridge} &
\textbf{Claude-Opus-4.7} &
\textbf{Codex-5.5} &
\textbf{\ourwork} \\
\midrule
S1 & 6,888  & 521   & II    & 10 (0+10)
& 0 (0+0) / 19
& 0 (0+0) / 1
& 0 (0+0) / 22
& 8 (0+8) / 42
& 7 (0+7) / 16
& \textbf{10 (0+10) / 11} \\

S2 & 14,034 & 1,086 & II    & 10 (0+10)
& 0 (0+0) / 13
& 0 (0+0) / 0
& 0 (0+0) / 8
& 7 (0+7) / 45
& 8 (0+8) / 13
& \textbf{10 (0+10) / 12} \\

S3 & 67,861 & 2,905 & I\&II & 273 (266+7)
& 35 (35+0) / 88
& 49 (49+0) / 92
& 106 (106+0) / 286
& 147 (141+6) / 311
& 72 (69+3) / 99
& \textbf{251 (245+6) / 267} \\

S4 & 54,894 & 3,395 & I\&II & 75 (62+13)
& 30 (30+0) / 61
& 42 (42+0) / 84
& 41 (41+0) / 226
& 34 (26+8) / 92
& 49 (41+8) / 65
& \textbf{69 (56+13) / 75} \\

S5 & 43,083 & 2,378 & I\&II & 121 (98+23)
& 7 (7+0) / 19
& 15 (15+0) / 23
& 66 (66+0) / 173
& 67 (54+13) / 100
& 94 (84+10) / 143
& \textbf{111 (89+22) / 119} \\

S6 & 86,181 & 2,033 & I\&II & 129 (109+20)
& 10 (10+0) / 27
& 24 (24+0) / 29
& 66 (66+0) / 183
& 70 (58+12) / 121
& 105 (92+13) / 130
& \textbf{113 (93+20) / 121} \\

S7 & 61,822 & 2,371 & I\&II & 144 (134+10)
& 44 (44+0) / 86
& 47 (47+0) / 57
& 70 (70+0) / 90
& 81 (75+6) / 201
& 69 (62+7) / 150
& \textbf{143 (134+9) / 156} \\
\midrule
\textbf{Total} & & & &
\textbf{762} &
126 / 313 &
177 / 286 &
349 / 988 &
414 / 912 &
404 / 616 &
\textbf{707 / 761} \\

\textbf{Recall} &
\multicolumn{3}{l}{$= N_{\text{correct}} / N_{\text{GT}}$} & &
16.5\% &
23.2\% &
45.8\% &
54.3\% &
53.0\% &
\textbf{92.8\%} \\

\textbf{Precision} &
\multicolumn{3}{l}{$= N_{\text{correct}} / N_{\text{output}}$} & &
40.3\% &
61.9\% &
35.3\% &
45.4\% &
65.6\% &
\textbf{92.9\%} \\
\bottomrule
\end{tabular}
}
\end{table*}

\noindent\textbf{Baselines.}
We compare \ourwork{} with representative baselines for both source identification and vulnerability discovery.
For source identification, we use \emph{SaTC}, \emph{HermeScan}, and \emph{Bridge}, which explicitly target externally reachable entry points, and prompting-based LLM baselines with \emph{Claude Code} (using \emph{Claude-Opus-4.7}) and \emph{Codex-5.5} (with GPT-5.5).
We also considered \emph{LARA}~\cite{rw_taint_3_lara}, but excluded it as it is not publicly available; after contacting the authors, we were informed that it is unavailable due to commercialization and intellectual-property restrictions.
We omit other prior approaches because they follow similar source-identification strategies with SaTC.
For vulnerability discovery, we compare against IoT firmware analysis tools, including \emph{FirmAgent}, \emph{HermeScan}, \emph{OctopusTaint}, and \emph{EmTaint}, as well as general-purpose static analyzers such as \emph{CodeQL} and \emph{Semgrep}.
For fairness, \emph{FirmAgent} uses the same LLM model as \ourwork{}.
We further compare with frontier LLM-based agents for vulnerability discovery, including \emph{Claude Code} with \emph{Claude-Opus-4.7}, \emph{Codex-5.5}, and \emph{Codex-Security}~\cite{codex_security}.
Unfortunately, we were unable to obtain access to Claude Code Security and Mythos.
We compute precision using each tool's deduplicated alerts and compare coverage using manually normalized unique vulnerabilities.

\subsection{RQ1: Comparison with the SOTA tools}
\label{eva:rq1_compare}

\begin{table*}[t]
\centering
\scriptsize
\setlength{\tabcolsep}{2.2pt}
\renewcommand{\arraystretch}{1.12}
\caption{Vulnerability discovery results on Dataset-GT. \textit{Alert}: reported vulnerabilities; \textit{Prec}: precision \(\frac{N_{\text{TP}}}{N_{\text{Alert}}}\); \textit{CC}: \emph{Claude Code}.}
\label{tab:vuln_compare_all}
\resizebox{\textwidth}{!}{
\begin{tabular}{lcccccccccccccccccccccccc}
\toprule
& \multicolumn{3}{c}{\textbf{FirmAgent}}
& \multicolumn{3}{c}{\textbf{HermeScan}}
& \multicolumn{3}{c}{\textbf{OctopusTaint}}
& \multicolumn{3}{c}{\textbf{EMTaint}}
& \multicolumn{3}{c}{\textbf{Semgrep}}
& \multicolumn{3}{c}{\textbf{CC claude-opus-4-7}}
& \multicolumn{3}{c}{\textbf{Codex-5.5}}
& \multicolumn{3}{c}{\textbf{\ourwork}} \\
\cmidrule(lr){2-4} \cmidrule(lr){5-7} \cmidrule(lr){8-10} \cmidrule(lr){11-13} \cmidrule(lr){14-16}
\cmidrule(lr){17-19} \cmidrule(lr){20-22} \cmidrule(lr){23-25}
\textbf{ID}
& \textbf{Alert} & \textbf{TP} & \textbf{Prec}
& \textbf{Alert} & \textbf{TP} & \textbf{Prec}
& \textbf{Alert} & \textbf{TP} & \textbf{Prec}
& \textbf{Alert} & \textbf{TP} & \textbf{Prec}
& \textbf{Alert} & \textbf{TP} & \textbf{Prec}
& \textbf{Alert} & \textbf{TP} & \textbf{Prec}
& \textbf{Alert} & \textbf{TP} & \textbf{Prec}
& \textbf{Alert} & \textbf{TP} & \textbf{Prec} \\
\midrule
S1
& 6 & 1 & 16.7\%
& 0 & 0 & 0
& 2 & 1 & 50.0\%
& 0 & 0 & 0
& 16 & 0 & 0
& 4 & 0 & 0
& 4 & 1 & 25.0\%
& 3 & \textbf{3} & \textbf{100.0\%} \\

S2
& 3 & 1 & 33.3\%
& 0 & 0 & 0
& 0 & 0 & 0
& 0 & 0 & 0
& 33 & 1 & 3.0\%
& 6 & 1 & 16.7\%
& 5 & 2 & 40.0\%
& 5 & \textbf{5} & \textbf{100.0\%} \\

S3
& 4 & 2 & 50.0\%
& 18 & 0 & 0
& 6 & 0 & 0
& 5 & 0 & 0
& 104 & 1 & 1.0\%
& 5 & 3 & 60.0\%
& 3 & 1 & 33.3\%
& 12 & \textbf{10} & \textbf{83.3\%} \\

S4
& 6 & 2 & 33.3\%
& 8 & 1 & 12.5\%
& 20 & 1 & 5.0\%
& 1 & 0 & 0
& 168 & 1 & 0.6\%
& 7 & 2 & 28.6\%
& 4 & 2 & 50.0\%
& 6 & \textbf{5} & \textbf{83.3\%} \\

S5
& 6 & 1 & 16.7\%
& 20 & 7 & 35.0\%
& 31 & 11 & 35.5\%
& 13 & 4 & 30.8\%
& 161 & 2 & 1.2\%
& 7 & 3 & 42.9\%
& 8 & 3 & 37.5\%
& 36 & \textbf{32} & \textbf{88.9\%} \\

S6
& 58 & 35 & 60.3\%
& 55 & 23 & 41.8\%
& 18 & 8 & 44.4\%
& 9 & 4 & 44.4\%
& 295 & 25 & 8.5\%
& 5 & 3 & 60.0\%
& 5 & 4 & 80.0\%
& 69 & \textbf{63} & \textbf{91.3\%} \\

S7
& 9 & 5 & 55.6\%
& 5 & 0 & 0
& 31 & 7 & 22.6\%
& 0 & 0 & 0
& 149 & 15 & 10.1\%
& 6 & 4 & 66.7\%
& 9 & 6 & 66.7\%
& 54 & \textbf{49} & \textbf{90.7\%} \\
\bottomrule
\end{tabular}
}
\end{table*}

We compare \ourwork{} with state-of-the-art approaches on \textbf{Dataset-GT}, covering both source identification and vulnerability discovery.

\subsubsection{Source Identification}
We compare the sources detected by \ourwork{}, traditional static analyzers (SaTC, HermeScan, and Bridge), and LLM-based baselines. \autoref{tab:source_compare} presents the source-identification results across 762 ground-truth sources. \ourwork{} successfully identifies 707 of them, achieving the highest recall of 92.8\% and a precision of 92.9\% (from 761 total outputs). In contrast, traditional static approaches struggle significantly: \emph{SaTC}, \emph{HermeScan}, and \emph{Bridge} achieve recalls of
16.5\%, 23.2\%, and 45.8\%, respectively. While the LLM-based baselines improve upon static tools—with \emph{Claude-Opus-4.7} reaching 54.3\% recall and \emph{Codex-5.5} achieving 53.0\%—they still lag substantially behind our approach. Overall, \ourwork{} outperforms the best LLM baseline by 38.5 percentage points, demonstrating its ability to recover more valid sources while introducing far fewer spurious candidates.
At the per-firmware level, \ourwork{} achieves full recall on the NETGEAR and D-LINK samples. For the remaining firmware, it maintains consistently high recall (87.6\% to 99.3\%) and precision (83.3\% to 94.0\%). For instance, it successfully recovers 251 out of 273 sources on the complex \texttt{ASUS RT\_AC68U} firmware and nearly all sources (143 of 144) on \texttt{EDIMAX BR\_6208AC}.
The remaining missed cases primarily stem from \texttt{ast-grep} parsing failures on irregular code fragments, conditional compilation branches, or heavily commented GPL code. These edge cases can corrupt the extracted structural representation, preventing the recovery of required upstream source constraints. Additionally, a small number of false positives arise from occasional AI hallucinations, though such instances remain rare in practice.

\noindent\textbf{Case Studies for Traditional baselines.}
On the two Type~II-only samples, NETGEAR R9000 and D-LINK DIR605, none of \emph{SaTC}, \emph{HermeScan}, or \emph{Bridge} identifies any valid source, while \ourwork{} recovers all 20 loop-listening sources. Their frontend--backend string matching fails on packet-driven inputs, whereas \ourwork{} captures them through Type~II source constraints.
As shown in \autoref{tab:source_compare}, all three tools fail to identify any Type~II source across the mixed-type samples, and still miss many Type~I entries. For example, on RT\_AC68U, they recover only 35, 49, and 106 sources, respectively. Their string-based extraction works mainly for explicit APIs such as \texttt{WebsGetVar}, but fails when taint is introduced through handler parameters, hidden handlers, or sources without frontend--backend string correspondences. Their false positives mainly come from incorrect string matching, where unrelated strings are treated as evidence of externally reachable sources.

\noindent\textbf{Case Studies for LLM-based baselines.}
LLM-based baselines can recover Type~II sources beyond explicit string matching, but their behavior is unstable across firmware families. For example, \emph{Codex-5.5} performs better on TEW800MB and TEW\_820AP but drops on the more complex RT\_AC68U, while \emph{Claude-Opus-4.7} is more stable but remains below \ourwork{}.
Their false positives mainly come from source-scope over-approximation, where generic read helpers, local configuration inputs, command-line inputs, or client-side utilities are incorrectly labeled as sources.
Under the single-round prompting setting, LLM-only reasoning lacks iterative evidence retrieval and explicit source constraints, making it less reliable on firmware with large handler tables and irregular registration logic.

\begin{figure}[t]
\centering
\includegraphics[width=2.4in]{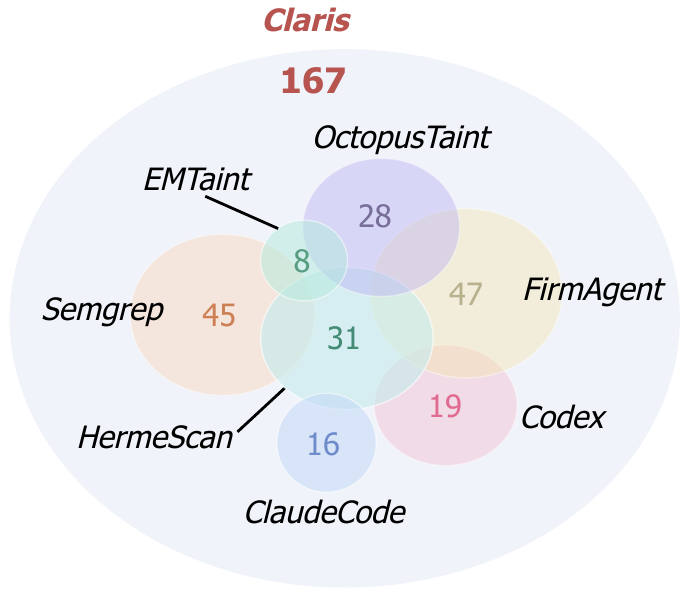}
\caption{Vulnerability Coverage Relationships.}
\label{fig_weien}
\end{figure}

\subsubsection{Vulnerability Discovery}
We evaluate vulnerability discovery on \emph{Dataset-GT} using manually validated reports, focusing on confirmed vulnerabilities, alert precision, and validation burden rather than absolute vulnerability recall.

\autoref{tab:vuln_compare_all} and \autoref{tab:overall_compare} summarize the results. Overall, \ourwork{} reports 185 alerts, of which 167 are confirmed as real vulnerabilities, achieving the highest precision of 90.3\%. In contrast, \emph{FirmAgent}, \emph{HermeScan}, \emph{OctopusTaint}, \emph{EMTaint}, \emph{Semgrep}, \emph{Claude Code (Opus 4.7)}, and \emph{Codex-5.5} confirm only 47, 31, 28, 8, 45, 16, and 19 real vulnerabilities, respectively, all with substantially lower precision. Compared with the strongest baseline, \ourwork{} finds 120 more confirmed vulnerabilities and improves precision by 39.2 percentage points.
\autoref{fig_weien} shows that every validated vulnerability reported by a baseline is also detected by \ourwork{}. \ourwork{} additionally identifies vulnerabilities that are not reported by any evaluated baseline.
We also evaluate the recently released \emph{Codex-Security}~\cite{codex_security} and report its results in Appendix \autoref{tab:appendix_codex_security}. It does not outperform the direct \emph{Codex-5.5} agent baseline, and we omit cost statistics because its research-preview access does not expose token usage.

\noindent\textbf{Case Studies for Traditional Baselines.}
Firmware-oriented analysis tools, including \emph{FirmAgent}, \emph{HermeScan}, \emph{OctopusTaint}, and \emph{EMTaint}, detect only a limited subset of the real vulnerabilities.
Among them, \emph{FirmAgent} performs best, confirming 47 vulnerabilities with 51.1\% precision, but still misses 120 vulnerabilities found by \ourwork{}.
\emph{HermeScan}, \emph{OctopusTaint}, and \emph{EMTaint} confirm only 31, 28, and 8 vulnerabilities, respectively.

Their false positives mainly arise from imprecise source-to-sink reasoning, as summarized in \autoref{tab:capability_coverage}.
A common case is \emph{source mismatch}, where the reported source is not actually controllable by external users, e.g., values from environment strings, local configuration files, or backward-traced variables that only coincidentally match frontend inputs.
Another major cause is the lack of semantic handling for sanitization and format constraints: these tools often ignore sanitizers such as bounded-copy operations and fail to reason about constraints introduced by format strings such as \texttt{\%d} or \texttt{\%02X}.
They also over-approximate infeasible paths, e.g., when downstream arguments are fixed by callers, variables are initialized to constants, or branch conditions make the suspicious path unreachable.
In addition, \emph{HermeScan} sometimes produces duplicate alerts due to insufficient merging.
Their false negatives mainly result from incomplete coverage of real firmware data flows.
\emph{FirmAgent} heavily depends on successful rehosting and fuzzing; when rehosting quality is poor, the exposed input surface becomes limited.
Static taint tools such as \emph{HermeScan}, \emph{OctopusTaint}, and \emph{EMTaint} further suffer from inaccurate source identification, taint loss in complex interprocedural flows, unsupported wrapper functions or sinks, and limited modeling of hidden interfaces and firmware-specific propagation patterns.

\noindent\textbf{Case Studies for Rule-based and LLM-based Baselines.}
\emph{Semgrep} reports by far the most alerts, 926, but only 45 are true positives, yielding a precision of just 4.9\%.
Although LLM baselines are less noisy, \emph{Claude Code (Opus 4.7)} and \emph{Codex-5.5} confirm only 16 and 19 vulnerabilities, respectively.
For \emph{Semgrep}, false positives mainly arise because its rules focus on dangerous APIs or local code patterns without fully checking source controllability, sanitization, or surrounding constraints.
As a result, it often reports fixed-value flows, duplicate sinks, or flows through wrappers and pointer-based propagations that cannot be modeled precisely.
For the LLM baselines, false positives mainly come from over-trusting plausible source--sink pairs while overlooking source scope, sanitization, and format constraints.
Their false negatives are also substantial.
\emph{Semgrep} is limited by predefined rules and shallow data-flow reasoning, making it insensitive to firmware-specific wrappers and non-canonical propagation patterns.
In contrast, the LLM baselines perform relatively shallow one-shot auditing and tend to focus on prominent bug classes such as buffer overflows and command injection, while often overlooking vulnerabilities such as redirection and XSS.
Overall, rule-based matching suffers from excessive false positives, whereas one-shot LLM auditing still lacks the deep and stable program understanding needed for firmware vulnerability discovery at scale.

\noindent\textbf{Efficiency and Economic Cost.}
As shown in \autoref{tab:overall_compare}, \ourwork{} requires 29.4 minutes per firmware sample on average.
\ourwork{} is slower than \emph{EMTaint} and \emph{Semgrep}, but faster and more
effective than \emph{FirmAgent} and \emph{OctopusTaint}.
Compared with the two LLM-based baselines, \ourwork{} has comparable analysis time.
In addition, \ourwork{} incurs an average monetary cost of \$1.9 per sample, compared with \$4.1 for \emph{FirmAgent}, \$2.7 for \emph{Claude Code}, and \$3.4 for \emph{Codex-5.5}.
This cost is modest given its precision gains.

\begin{table}[t]
\centering
\footnotesize
\setlength{\tabcolsep}{4pt}
\renewcommand{\arraystretch}{1.12}
\caption{Performance, efficiency, and cost comparison. \textit{Prec.}: \textit{TP}/\textit{Alerts}. \textit{Avg. Time/Cost} are per-firmware averages.}
\label{tab:overall_compare}
\resizebox{\columnwidth}{!}{
\begin{tabular}{lccccc}
\toprule
\textbf{Method} & \textbf{Alerts} & \textbf{TPs} & \textbf{Prec.} & \textbf{Avg. Time} & \textbf{Avg. Cost} \\
\midrule
\ourwork{}                & 185 & 167 & 90.3\% & 29.4 min & \$1.9\\
FirmAgent               & 92  & 47  & 51.1\% & 57.9 min       & \$4.1  \\
HermeScan               & 106 & 31  & 29.2\% & 26.3 min & -- \\
OctopusTaint            & 108 & 28  & 25.9\% & 151.7 min & -- \\
EMTaint                 & 28  & 8   & 28.6\% & 11.7 min       & -- \\
Semgrep                 & 926  & 45   & 4.9\% & 2.4 min  & -- \\
Claude Code (Opus 4.7)  & 40  & 16  & 40.0\% & 25.3 min       & \$2.7 \\
Codex-5.5              & 38  & 19  & 50.0\% & 30.5 min       & \$3.4 \\
\bottomrule
\end{tabular}
}
\end{table}

\subsection{RQ2: Ablation Study}

\begin{table}[t]
\centering
\small
\setlength{\tabcolsep}{4.5pt}
\renewcommand{\arraystretch}{1.12}
\caption{Ablation results on Dataset-GT.
\ourwork{}-Source denotes the variant with Source API
Identification enabled, and \ourwork{}-Verify denotes the
variant with Constraint-Guided Taint Analysis enabled.
\ourwork{}-LLMDFA and \ourwork{}-w/o-Z3 use LLMDFA-based
and LLM-only verification, respectively.}
\label{tab:ablation}
\resizebox{0.82\columnwidth}{!}{
\begin{tabular}{lcccc}
\toprule
\textbf{Setting} &
\textbf{Alerts} &
\textbf{TP} &
\textbf{FP} &
\textbf{Prec.} \\
\midrule

LLM-CodeQL
    & 488 & 69  & 419 & 14.1\% \\

\ourwork{}-Source
    & 345 & 167 & 178 & 48.4\% \\

\ourwork{}-Verify
    & 108 & 69  & 39  & 63.9\% \\

\ourwork{}-LLMDFA
    & 136 & 88  & 48 & 64.7\% \\

\ourwork{}-w/o-Z3 (LLM)
    & 237 & 166 & 71 & 70.0\% \\

\midrule

\textbf{\ourwork{}-Full}
    & \textbf{185}
    & \textbf{167}
    & \textbf{18}
    & \textbf{90.3\%} \\

\bottomrule
\end{tabular}
}
\end{table}

We conduct an ablation study to evaluate two key components of \ourwork{}: \emph{Source API Identification} and the symbolic verification module of \emph{Constraint-Guided Taint Analysis}. We also include an LLM-assisted CodeQL framework~\cite{rw_llm_2_iris} adapted to IoT-oriented C code, as the LLM-CodeQL baseline without our source validation or symbolic verification. \ourwork{}-LLMDFA and \ourwork{}-w/o-Z3 retain all preceding stages but replace our verification backend with LLMDFA~\cite{llmdfa} and an LLM-only feasibility judgment, respectively. All variants are evaluated
on Dataset-GT.

\noindent\textbf{Effectiveness of Source API Identification.}
As shown in \autoref{tab:ablation}, \ourwork{}-Source reports 345 alerts, including 167 true positives and 178 false positives, yielding a precision of 48.4\%.
While it detects the same 167 true vulnerabilities as the full system, the lack of false-positive reduction introduces 160 additional false positives and substantially lowers precision.
This result shows that this stage helps identify more valid source APIs, but without the false-positive reduction stage, it still produces many false alarms.

\noindent\textbf{Effectiveness of Constraint-Guided Taint Analysis.}
As shown in \autoref{tab:ablation}, \ourwork{}-Verify reports 108 alerts, including 69 true positives, yielding a precision of 63.9\%.
Compared with the full system, \ourwork{}-Verify misses 98 vulnerabilities.
This result shows that false-positive reduction alone cannot find many real vulnerabilities without first identifying valid sources.
Thus, comprehensive source API identification is critical for recall, while symbolic verification mainly improves precision by validating source-to-sink constraints.
We manually cross-checked 100 randomly sampled pruned paths, including corrected cases, against source code; their constraints were semantically faithful, with no incorrect pruning. Rare unverifiable cases are re-evaluated with additional context.

\noindent\textbf{Comparison with the LLM-CodeQL Baseline.}
As shown in \autoref{tab:ablation}, LLM-CoelQL reports 488 alerts, but only 69 are true positives, yielding a precision of 14.1\%.
In contrast, \ourwork{} increases true positives from 69 to 167 and reduces false positives from 419 to 18.
This shows that LLM-generated CodeQL specifications alone are insufficient for IoT firmware analysis; \ourwork{} further needs source API identification with backward constraint analysis and constraint-guided taint analysis to handle firmware-specific sources and noisy interprocedural taint paths.

\noindent\textbf{Comparison of Verification Backends.}
As shown in \autoref{tab:ablation}, \ourwork{}-LLMDFA and
\ourwork{}-w/o-Z3 achieve precisions of 64.7\% and 70.0\%,
respectively, compared with 90.3\% for \ourwork{}-Full.
Compared with \ourwork{}-LLMDFA, \ourwork{}-Full increases
true positives from 88 to 167, showing that incremental
construction better preserves constraints across complex
interprocedural paths. Compared with \ourwork{}-w/o-Z3,
\ourwork{}-Full retains nearly the same true positives
(167 versus 166) while reducing false positives from 71 to 18.

\subsection{RQ3: Discovery of New Vulnerabilities}
\begin{table}[!t]
\centering
\small
\setlength{\tabcolsep}{4pt}
\renewcommand{\arraystretch}{1.1}
\caption{Unknown vulnerabilities discovered in Dataset-New. Parentheses indicate  non-web services.}
\label{tab:unknown_vuln_vendor}
\resizebox{\columnwidth}{!}{
\begin{tabular}{l c|cccc}
\toprule
\multirow{2}{*}{\textbf{Vendor}} &
\multirow{2}{*}{\textbf{\#Samples}} &
\multicolumn{4}{c}{\textbf{\#Unknown Vuln.}} \\
\cmidrule(lr){3-6}
& & \textbf{\ourwork{}} & \textbf{FirmAgent} & \textbf{HermeScan} & \textbf{Codex-5.5} \\
\midrule
ASUS     & 3  & 14 (5)   & 2 (0)  & 1 (0)  & 5 (1)  \\
D-LINK   & 7  & 29 (11)  & 5 (0)  & 3 (0)  & 9 (4)  \\
EDIMAX   & 9 & 36 (3)   & 6 (0)  & 3 (0)  & 13 (0) \\
NETGEAR  & 4  & 18 (6)   & 3 (0)  & 2 (0)  & 6 (2)  \\
TRENDNET & 6  & 35 (8)   & 5 (0)  & 3 (0)  & 14 (4) \\
\midrule
\textbf{Total} & \textbf{29} & \textbf{132 (33)} & \textbf{21 (0)} & \textbf{12 (0)} & \textbf{47 (11)} \\
\bottomrule
\end{tabular}
}
\end{table}

We use \ourwork{} to discover previously unknown vulnerabilities in Dataset-New.
As shown in \autoref{tab:unknown_vuln_vendor}, \ourwork{} discovers 132 unknown vulnerabilities across 29 firmware samples.
The vulnerability categories cover buffer overflows, command injection, XSS, page redirection, and other memory-safety or input-validation flaws.
The affected firmware releases span 2013--2025, indicating that some vulnerabilities remained undiscovered for up to 13 years.
Notably, 33 are non-web-handler vulnerabilities (25.0\%), suggesting that substantial attack surfaces exist beyond websites.
Based on the RQ1 results, we select the best-performing tools with different
technical approaches as baselines: \emph{FirmAgent} for dynamic
fuzzing, \emph{HermeScan} for firmware-oriented static taint analysis, and
\emph{Codex-5.5} for LLM-agent-based auditing.
They identify only 21, 12, and 47 unknown vulnerabilities, respectively, all of which are also covered by \ourwork{}. In particular, \emph{FirmAgent} and \emph{HermeScan} do not identify any non-web vulnerabilities, while \emph{Codex-5.5} identifies only 11.

\begin{table}[t]
\centering
\footnotesize
\setlength{\tabcolsep}{5pt}
\renewcommand{\arraystretch}{1.12}
\caption{Model-choice evaluation of \ourwork{} on TEW\_820AP.}
\label{tab:model_choice}
\begin{tabular}{lrrr}
\toprule
\textbf{Model} & \textbf{Accuracy (\%)} & \textbf{Time (min)} & \textbf{Cost (\$)} \\
\midrule
\multicolumn{4}{c}{\textbf{LLM-aided Source Labeling (1,234 requests)}} \\
\midrule
gpt-4o-mini & 89.6 & 43.8 & 1.72 \\
qwen3-235b-a22b(\textit{default}) & \textbf{93.4} & 52.6 & 2.91 \\
gpt-5 & 94.1 & 68.3 & 14.86 \\
\midrule
\multicolumn{4}{c}{\textbf{LLM-Agent-Based Symbolic Verification (232 requests)}} \\
\midrule
gpt-4o-mini & 84.7 & 38.9 & 1.58 \\
qwen3-235b-a22b & 87.5 & 50.8 & 1.85 \\
gpt-5(\textit{default}) & \textbf{92.8} & 56.6 & 5.49 \\
\bottomrule
\end{tabular}
\end{table}

\subsection{RQ4: Practical Cost of \ourwork{}}

We examine the practical cost of \ourwork{} on TEW\_820AP,
which has the largest codebase in Dataset-GT (86,181 LoC)
while containing a near-median number of ground-truth sources
(129).
To control cost, \ourwork{} avoids applying state-of-the-art LLMs to all
analysis tasks. \autoref{tab:model_choice} compares several lower-cost
models in terms of cost, runtime, and accuracy.
The cost depends on both input/output token lengths and token prices. While
source labeling generates significantly more output tokens than path
verification, \texttt{gpt-5} is much more expensive than other models for source
identification due to its higher token price.
Considering both cost and effectiveness, we select \texttt{qwen3-235b-a22b} for source labeling and reserve
\texttt{gpt-5}~\cite{gpt-5} for constraint-based path verification, where stronger reasoning reliability is required.
It takes \textbf{109.2} minutes and costs \textbf{\$8.4} to finish running the
complete pipeline from source identification to taint analysis. For the RQ3 experiment on Dataset-New, the average per-sample overhead of \ourwork{} is \textbf{87.3} minutes and \textbf{\$6.5}.

\section{Related Work}

\noindent \textbf{IoT Vulnerability Detection.}
Prior static analysis tools for IoT firmware~\cite{rw_taint_1_satc, rw_taint_2_mango, rw_taint_3_lara, hermescan, OctopusTaint, rw_taint_4_liva, static_1_firmalice, static_2_neutaint, static_3_dtaint, static_4_fits} generally face three main limitations. First, {frontend string-guided approaches} (e.g., SaTC~\cite{rw_taint_1_satc}, HermeScan~\cite{hermescan}, and the LLM-assisted LIVA~\cite{rw_taint_4_liva}) rely heavily on explicit string matching to locate taint sources, systematically missing hidden interfaces, .so libraries, and string-less sources. Second, {heavyweight analyses} like Mango~\cite{rw_taint_2_mango} employ angr-based backward tracing, which incurs high overhead and is limited by predefined syscall models. Third, {pseudocode-based LLM methods} like LARA~\cite{rw_taint_3_lara} struggle with decompilation artifacts (e.g., variable obfuscation) and lack explicit verification of reported flows. This limits their report precision and shifts a large validation burden
to human experts.

Recent dynamic analysis works~\cite{rw_fuzz_6_firmafl, rw_fuzz_5_firmae, rw_fuzz_2_labrador, rw_fuzz_3_mgptfuzz, rw_fuzz_4_Firmadyne, rw_fuzz_1_Liu0LZLLF24, rw_fuzz_7_emfuzz, rw_fuzz_8_iotfuzzer, rw_ruzz_9_srfuzzer} primarily focus on IoT firmware fuzzing. While tools like RIoTFuzzer~\cite{rw_fuzz_1_Liu0LZLLF24}, Labrador~\cite{rw_fuzz_2_labrador}, and mGPTFuzz~\cite{rw_fuzz_3_mgptfuzz} employ direct black-box fuzzing, frameworks such as Firmadyne~\cite{rw_fuzz_4_Firmadyne}, FirmAE~\cite{rw_fuzz_5_firmae}, and FirmAFL~\cite{rw_fuzz_6_firmafl} rely on firmware emulation to facilitate testing.
However, low execution coverage and crash-based oracles limit these methods mainly to memory-corruption bugs, often missing non-crashing flaws such as command injection.

\noindent \textbf{Program Analysis for C/C++ Code.} Traditional program analysis for C/C++ primarily targets vulnerability detection and functional correctness at the source level. Recent advancements have focused on improving the scalability and precision of these techniques. To enhance analysis efficiency, Panda~\cite{panda} accelerates Compiler-Based Tools (CBTs) by decoupling them from the build process and leveraging parallelism, while IceBear~\cite{rw_c_2_icebear} introduces fine-grained incremental static analysis to minimize redundant checks. On the formal verification front, VST-A~\cite{rw_c_3_vsta} utilizes annotation-based methods to provide rigorous soundness proofs for functional correctness.
However, adapting them to IoT firmware requires substantial
overhead and manual workload, limiting their applicability.

\noindent \textbf{LLM-based Vulnerability Detection.} LLMs~\cite{pentestgpt, gptscan, zerofuzzer} show significant promise in software vulnerability detection.
Recent efforts enhance LLM capabilities by incorporating structural code semantics and execution context. For example, LLMxCPG\cite{rw_llm_4_llmxcpg} and IRIS~\cite{rw_llm_2_iris} combine LLMs with Code Property Graphs (CPGs)\cite{CPG} and static analysis to enable multi-function and whole-repository reasoning. Similarly, VulSim\cite{rw_llm_3_vulsim} utilizes multi-dimensional embeddings to capture semantic features, while JITVul~\cite{rw_llm_1_jitvul} and ReAct-based agents~\cite{react} leverage commit histories and interprocedural contexts to outperform vanilla LLMs.
Despite their advancements, these general-purpose approaches are primarily designed for standard software repositories. They lack the domain-specific adaptations required to navigate the unique architectural complexities of IoT firmware, such as intricate cross-component taint flows and specialized backend interfaces. Our work addresses this critical gap, providing a tailored, LLM-driven solution for efficient and accurate IoT firmware security auditing during development.

\noindent \textbf{LLM-assisted Static Analysis.} Recent studies leverage LLMs to generate or refine static analysis rules rather than directly analyzing program execution paths. For instance, RuleRefiner~\cite{rw_llm_rule_1_25ASE_RuleRefiner} repairs defective analyzer rules, KNighter~\cite{rw_llm_rule_3_knighter} synthesizes Clang Static Analyzer checkers from historical patches, and QLPro~\cite{rw_llm_rule_2_qlpro} integrates LLMs with CodeQL to formulate project-specific scanning queries.
However, these approaches are fundamentally rule-centric and lack rigorous post-generation path verification. Consequently, when adapted to complex cross-component taint analysis in IoT firmware, they still suffer from high rates of both false positives and false negatives.

\section{Discussion}

\noindent \textbf{Limitations and Future Work.}
Despite its effectiveness, \ourwork{} has two main limitations.
First, \ourwork{} currently requires firmware source code, as it is
designed for shift-left auditing at the source level. Extending it to
binary-only firmware would require reverse engineering that preserves
function boundaries, handler registration and dispatch relations,
callback tables, constants, and control- and data-flow semantics.
Original variable names are not essential, but losing these structures
may affect source and path verification. Supporting binary-only firmware
remains future work~\cite{reverse,depgt,fidelitygpt}. Our scope aligns
with pre-release auditing by manufacturers with source access. Thus, we believe our scope is substantial.
Second, \ourwork{} inherits CodeQL's~\cite{codeql2026} limitations in handling complex pointer behaviors and cross-file propagation. Enhancing pointer-sensitive and alias-aware reasoning will further improve the completeness and robustness of our taint analysis.

\noindent\textbf{Potential Training Data Contamination.}
LLM baselines may benefit from contamination on Dataset-GT, as public firmware
vulnerabilities can appear in CVE records, blogs, or prior papers. This mainly
favors general-purpose LLM agents, but has limited impact on \ourwork{}, as it
primarily relies on CodeQL path extraction and constraint-based verification.
On Dataset-New, \ourwork{} demonstrates stronger vulnerability
discovery capability by finding substantially more vulnerabilities than LLM
baselines.

\section{Conclusion}

In this paper, we present \ourwork{}, a highly precise framework for detecting
IoT vulnerabilities from firmware source code. \ourwork{} leverages LLM-agents to interpret hard-to-model program semantics
and convert them into checkable constraints. It combines backward constraint
analysis for source validation with symbolic path verification for taint-path
validation. These mechanisms can significantly reduce LLM hallucinations and improve precision while preserving high recall.
Across 36 real-world firmware codebases, \ourwork{} identifies 707 of 762 ground-truth sources, confirms 167 real vulnerabilities, and substantially outperforms prior research prototypes, industrial tools, and frontier LLM baselines.
To our knowledge, \ourwork{} is the first source-level IoT firmware analysis framework to systematically cover both Web and non-Web services.
It further uncovers 132 previously unknown vulnerabilities in real-world firmware, 38 of which have been assigned CVE identifiers, demonstrating \ourwork{}'s potential for shift-left vulnerability detection in vendors' firmware development phases.

\clearpage

\newpage
\section*{Ethical Consideration}
This study follows responsible disclosure practices.
All firmware source code and firmware binary images analyzed in this work were publicly available and obtained from official IoT device vendors' websites.
Our analysis is conducted only in locally prepared validation environments, without active probing of deployed devices, Internet-wide scanning, or interaction with real users.
Thus, the vulnerability discovery and validation process does not affect any production devices or users.

For each confirmed vulnerability, we report the issue to the corresponding vendor and, when applicable, to vulnerability coordination authorities such as CVE/CNA organizations, MITRE, or VulDB.
Before vendor remediation is completed or the coordinated disclosure process concludes, we do not release exploit details, proof-of-concept code, or device-specific triggering procedures.
The paper only presents aggregated results and high-level vulnerability categories.
Our work does not involve human subjects, animals, healthcare, military, or environmental applications, and follows the ethical guidelines of the conference.

\bibliographystyle{plain}
\bibliography{bib}

\appendix

\begin{table}[t]
\centering
\scriptsize
\setlength{\tabcolsep}{4.2pt}
\renewcommand{\arraystretch}{1.12}
\caption{Supplementary vulnerability discovery results of \emph{Codex-Security} on Dataset-GT. Sample IDs correspond to \autoref{tab:dataset_overview}. \textit{Prec} is computed as $P=\frac{N_{\text{TP}}}{N_{\text{Alert}}}$.}
\label{tab:appendix_codex_security}
\resizebox{0.7\columnwidth}{!}{
\begin{tabular}{lcccc}
\toprule
\textbf{ID} & \textbf{Alert} & \textbf{TP} & \textbf{Prec} & \textbf{Time} \\
\midrule
S1 & 0 & 0 & 0 & 18 min \\
S2 & 2 & 1 & 50.0\% & 22 min \\
S3 & 3 & 1 & 33.3\% & 19 min \\
S4 & 3 & 2 & 66.7\% & 22 min \\
S5 & 4 & 2 & 50.0\% & 25 min \\
S6 & 3 & 2 & 66.7\% & 21 min \\
S7 & 5 & 3 & 60.0\% & 26 min \\
\midrule
\textbf{Total} & 20 & 11 & 55.0\% & -- \\
\bottomrule
\end{tabular}
}
\end{table}

\begin{table}[t]
\centering
\footnotesize
\setlength{\tabcolsep}{6pt}
\renewcommand{\arraystretch}{1.22}
\caption{Representative sanitizer categories.}
\label{tab:sanitizer_examples}
\resizebox{0.98\columnwidth}{!}{
\begin{tabular}{c l l}
\toprule
\textbf{ID} & \textbf{Category} & \textbf{Code Pattern} \\
\midrule
B1 & Length bound &
\begin{tabular}[c]{@{}l@{}}
\texttt{snprintf(buf, sizeof(buf), "\%s", x);} \\
\texttt{strncpy(dst, x, n);}
\end{tabular} \\[2pt]

\rowcolor{gray!14}
B2 & Format transform &
\begin{tabular}[c]{@{}l@{}}
\texttt{sprintf(buf, "\%d", atoi(x));} \\
\texttt{sprintf(buf, "\%02X", c);}
\end{tabular} \\[2pt]

B3 & Char filtering &
\begin{tabular}[c]{@{}l@{}}
\texttt{if (isWhiteList(c)) \{...\}} \\
\texttt{xssBlockList(input, output);}
\end{tabular} \\[2pt]

\rowcolor{gray!14}
B4 & Validity check &
\texttt{if (len < MAX \&\& valid(x)) use(x);} \\
\bottomrule
\end{tabular}
}
\end{table}

\subsection{Open Science} %

We will release the implementation of \ourwork{} and the benchmark metadata to support reproducibility and follow-up research.
To avoid enabling misuse, the released artifacts will exclude exploit code, proof-of-concept payloads, and sensitive details of vulnerabilities that have not completed responsible disclosure.
The detailed ground truth, validation records, and experimental results will be released together with the implementation.

\subsection{Generative AI Usage}
We used Google Gemini only to polish the writing, such as improving grammar and wording.
All edits were checked and finalized by the authors.

\subsection{Example of CodeQL Path Report}

\autoref{lst:codeql_path_report} shows a simplified CodeQL path report produced by \ourwork{}.
The original \textit{SARIF} output contains detailed metadata, including rule descriptions, physical locations, and nested code-flow objects.
For readability, the excerpt keeps only the fields used by \ourwork{}: the rule identifier, alert message, source location, sink location, and compact taint-flow path.

\lstdefinelanguage{json}{
  basicstyle=\ttfamily\scriptsize,
  breaklines=true,
  showstringspaces=false,
  morestring=[b]",
  stringstyle=\color{black},
}
\begin{lstlisting}[
  language=json,
  basicstyle=\ttfamily\scriptsize,
  breaklines=true,
  frame=single,
  caption={Simplified CodeQL taint-flow path report.},
  label={lst:codeql_path_report}
]
{
  "ruleId": "cpp/generic-taint-flow",
  "message": "User-controlled input flows into a sensitive sink without proper validation",

  "source": {
    "file": "shared/broadcom.c",
    "line": 21825,
    "column": 27,
    "node": "wp"
  },

  "sink": {
    "file": "shared/broadcom.c",
    "line": 21861,
    "column": 17,
    "node": "websWrite"
  },

  "taintPath": [
    { "line": 21825, "node": "wp" },
    { "line": 21825, "node": "page" },
    { "line": "...",   "node": "..." },
    { "line": 21861, "node": "websWrite" }
  ]
}
\end{lstlisting}

\subsection{LLM Prompt Templates}

This section summarizes the core prompt templates used by \ourwork{}.
Text in braces is dynamically instantiated for each API candidate or taint path.
For brevity, we omit formatting instructions and repeated JSON fields; the complete prompts will be released with our artifacts.

\begin{lstlisting}[
basicstyle=\ttfamily\scriptsize,
breaklines=true,
frame=single,
caption={Prompt template for LLM-aided source tagging.},
label={lst:prompt_source_labeling}
]
System:
You are an expert security analyst specializing in taint analysis for {LANGUAGE} code.
Analyze the given function and decide whether it introduces externally controlled input.

A source introduces a new untrusted origin by reading external input, establishing an input channel, or extracting data from externally sourced containers.
Do not label pure helpers, constants, authentication-only secrets, or internal control objects as sources.
If the current evidence is insufficient, request additional call-site context instead of guessing.

Allowed actions:
1. Return a final source label with a short technical reason.
2. Request more call-site context using:
   codeql_inspect_callsite_context({CALL_FILE}, {CALL_LINE}, {WINDOW})

Return JSON only.

User:
API Metadata:
{API_METADATA_JSON}

Function Body:
{FUNCTION_BODY_WITH_LINE_NUMBERS}

Call Sites:
{CALLSITE_CONTEXT}

Determine whether this API should be labeled as a taint source.
\end{lstlisting}

\begin{lstlisting}[
basicstyle=\ttfamily\scriptsize,
breaklines=true,
frame=single,
caption={Prompt template for PCBuilder.},
label={lst:prompt_pcbuilder}
]
System:
You are an expert in symbolic execution and taint-path reasoning.
Given a fixed taint path and relevant sliced code, construct symbolic constraints needed for the path to trigger the reported vulnerability.
Do not explore new paths.

Track:
- tainted variables and propagation dependencies;
- branch conditions, early exits, and sink preconditions;
- cross-function argument/return propagation;
- constants, hardcoded values, overwrites, and non-user-controllable objects;
- sanitizers and format constraints such as snprintf, strncpy, strlcpy, %.Ns, and integer bounds.

Output SMT-LIB constraints suitable for Z3.
If the path is clearly not vulnerable, mark it as benign and explain why.
Return JSON only.

User:
Path ID:
{PATH_ID}

Taint Path Locations:
{TAINT_PATH_LOCATIONS_JSON}

Sliced Source Code:
{NUMBERED_SOURCE_SNIPPETS}

Generate path constraints and SMT-LIB for this fixed taint path.
\end{lstlisting}

\begin{lstlisting}[
basicstyle=\ttfamily\scriptsize,
breaklines=true,
frame=single,
caption={Prompt template for Z3Solver.},
label={lst:prompt_z3solver}
]
System:
You are a constraint-solving agent using Z3.
Given SMT-LIB constraints generated by PCBuilder, determine whether the path is satisfiable and whether it can trigger the reported vulnerability.

Rules:
- SAT means the constraints admit concrete assignments.
- UNSAT means the path is infeasible.
- A reachable path is still not vulnerable if the sink value is sanitized, hardcoded, bounded, or not user-controllable.
- Return concise machine-readable JSON.

User:
Path ID: {PATH_ID}
Source: {SOURCE_LOCATION}
Sink: {SINK_LOCATION}

SMT-LIB Constraints:
{SMTLIB_OUTPUT}

Use Z3 to determine satisfiability and whether the path is vulnerable.
\end{lstlisting}

\subsection{Customized CodeQL Taint Propagation}
\label{app:codeql}

\ourwork{} extends CodeQL's standard data flow with firmware-specific propagation rules. \autoref{lst:codeql-template} presents several simplified, representative examples rather than the complete set of propagation rules used by \ourwork{}.

\begin{lstlisting}[
  basicstyle=\ttfamily\scriptsize,
  columns=fullflexible,
  breaklines=true,
  frame=single,
  caption={Simplified examples of customized taint-propagation rules used by \ourwork{}.},
  label={lst:codeql-template}
]
predicate isAdditionalFlowStep(
    DataFlow::Node prev,
    DataFlow::Node next) {

  // Firmware-specific wrapper propagation
  exists(Call c, int inputIndex, int outputIndex |
    isWrapperFlow(c, inputIndex, outputIndex) and
    c.getArgument(inputIndex) = prev.asExpr() and
    c.getArgument(outputIndex) = next.asExpr()
  )

  or

  // Formatted-string propagation
  exists(Call c, int inputIndex |
    c.getTarget().hasName("snprintf") and
    inputIndex >= 2 and
    c.getArgument(inputIndex) = prev.asExpr() and
    c.getArgument(0) = next.asExpr()
  )

  or

  // Argument-to-return propagation
  exists(Call c |
    c.getTarget().hasName("strchr") and
    c.getArgument(0) = prev.asExpr() and
    c = next.asExpr()
  )

  or

  // Structure-field propagation
  exists(FieldAccess fa |
    (next.asExpr() = fa or
     next.asIndirectExpr() = fa) and
    (prev.asExpr() = fa.getQualifier() or
     prev.asIndirectExpr() = fa.getQualifier())
  )
}
\end{lstlisting}

Here, \texttt{isWrapperFlow} represents firmware-specific wrapper summaries that specify the corresponding input and output argument indices. These examples are illustrative; the implementation additionally contains API- and firmware-specific propagation rules. They customize taint propagation without modifying the CodeQL engine.

\makeatletter
\setlength{\@dblfptop}{0pt}
\makeatother

\begin{table*}[!p]
\centering
\scriptsize
\setlength{\tabcolsep}{2.0pt}
\renewcommand{\arraystretch}{1.12}
\caption{
Taxonomy of common failure modes in existing IoT taint-analysis
tools and representative constraints extracted by \ourwork{}.
S1--S2 are source-identification issues; T1--T6 are
taint-analysis or reporting issues. The constraints are shown
in simplified SMT-LIB form.
}
\label{tab:error_taxonomy_examples}

\begin{tabular}{
c
c
p{0.325\textwidth}
p{0.285\textwidth}
p{0.235\textwidth}
}
\toprule
\textbf{ID}
&
\textbf{Effect}
&
\textbf{Representative Code}
&
\textbf{Failure Mode}
&
\textbf{Extracted Constraint by \ourwork}
\\
\midrule

S1 & FP &
\begin{minipage}[t]{\linewidth}
{\ttfamily\tiny
\begin{tabular}{@{}l@{}}
\detokenize{fp = fopen(server.config_file, "r");}\\
\detokenize{getPacket(fp, buf, sizeof(buf));}\\
\detokenize{parse_local_config(buf);}\\
\detokenize{start_httpd();}
\end{tabular}
}
\end{minipage}
&
\textbf{Including unexposed sources.}
Internal configuration values or unexposed flows are mistakenly
treated as externally reachable sources.
&
\begin{minipage}[t]{\linewidth}
\centering
\vspace{0.7em}
\textit{N/A}
\end{minipage}
\\

\rowcolor{gray!8}
S2 & FN &
\begin{minipage}[t]{\linewidth}
{\ttfamily\tiny
\begin{tabular}{@{}l@{}}
\detokenize{bytes = read(fd, packet, sizeof(struct dhcpMessage));}\\
\detokenize{if (ntohl(packet->cookie) != DHCP_MAGIC)}\\
\hspace*{1.4em}\detokenize{return -1;}\\
\detokenize{hostname = get_option(packet, DHCP_HOST_NAME);}
\end{tabular}
}
\end{minipage}
&
\textbf{Missing non-string sources.}
Socket- or packet-derived inputs are missed because they lack
explicit URL or key-string cues.
&
\begin{minipage}[t]{\linewidth}
\centering
\vspace{0.7em}
\textit{N/A}
\end{minipage}
\\

\midrule

T1 & FP &
\begin{minipage}[t]{\linewidth}
{\ttfamily\tiny
\begin{tabular}{@{}l@{}}
\detokenize{cmd = get_json(root, "SystemCmd");}\\
\detokenize{mode = get_json(root, "mode");}\\
\detokenize{if (strcmp(mode, "diag") != 0)}\\
\hspace*{1.4em}\detokenize{return;}\\
\detokenize{if (!is_admin_session(wp))}\\
\hspace*{1.4em}\detokenize{return;}\\
\detokenize{system(cmd);}
\end{tabular}
}
\end{minipage}
&
\textbf{Unrecognized infeasible paths.}
Conflicting branch or authorization conditions cause infeasible
paths to be reported as vulnerable.
&
\begin{minipage}[t]{\linewidth}
{\ttfamily\tiny
\begin{tabular}{@{}l@{}}
\detokenize{(declare-const mode String)}\\
\detokenize{(declare-const is_admin Bool)}\\
\detokenize{(assert (= mode "diag"))}\\
\detokenize{(assert (= is_admin true))}\\
\detokenize{(assert (= is_admin false))}
\end{tabular}
}
\end{minipage}
\\

\rowcolor{gray!8}
T2 & FN &
\begin{minipage}[t]{\linewidth}
{\ttfamily\tiny
\begin{tabular}{@{}l@{}}
\detokenize{host = websGetVar(wp, "host", "");}\\
\detokenize{exec_ping_wrapper(host);}\\
\detokenize{void exec_ping_wrapper(char *host_arg) }\textbraceleft\\
\hspace*{1.4em}\detokenize{strlcat(cmd, host_arg, sizeof(cmd));}\\
\hspace*{1.4em}\detokenize{system(cmd);}\\
\textbraceright
\end{tabular}
}
\end{minipage}
&
\textbf{Incomplete path tracking.}
Valid flows are missed when analysis stops at wrapper calls and
fails to propagate the symbolic input to the real sink.
&
\begin{minipage}[t]{\linewidth}
{\ttfamily\tiny
\begin{tabular}{@{}l@{}}
\detokenize{(declare-const host String)}\\
\detokenize{(declare-const cmd_prefix String)}\\
\detokenize{(declare-const cmd String)}\\
\detokenize{(assert (= cmd}\\
\hspace*{1.0em}\detokenize{(str.++ cmd_prefix host)))}
\end{tabular}
}
\end{minipage}
\\

T3 & FP &
\begin{minipage}[t]{\linewidth}
{\ttfamily\tiny
\begin{tabular}{@{}l@{}}
\detokenize{msg = websGetVar(wp, "message", "");}\\
\detokenize{safe_msg = XSSCheckList(msg);}\\
\detokenize{snprintf(buf, sizeof(buf), html_template, safe_msg);}\\
\detokenize{websWrite(wp, buf);}
\end{tabular}
}
\end{minipage}
&
\textbf{Unmodeled sanitizer/format semantics.}
The sanitizer establishes a safety condition that conflicts with
the exploit condition, but this constraint is ignored.
&
\begin{minipage}[t]{\linewidth}
{\ttfamily\tiny
\begin{tabular}{@{}l@{}}
\detokenize{(declare-const msg String)}\\
\detokenize{(declare-const safe_msg String)}\\
\detokenize{(declare-fun XSSCheckList}\\
\hspace*{1.0em}\detokenize{(String) String)}\\
\detokenize{(declare-fun IsXSSUnsafe}\\
\hspace*{1.0em}\detokenize{(String) Bool)}\\
\detokenize{(assert (= safe_msg}\\
\hspace*{1.0em}\detokenize{(XSSCheckList msg)))}\\
\detokenize{(assert (not}\\
\hspace*{1.0em}\detokenize{(IsXSSUnsafe safe_msg)))}\\
\detokenize{(assert (IsXSSUnsafe safe_msg))}
\end{tabular}
}
\end{minipage}
\\

\rowcolor{gray!8}
T4 & FP &
\begin{minipage}[t]{\linewidth}
{\ttfamily\tiny
\begin{tabular}{@{}l@{}}
\detokenize{schedule = websGetVar(wp, name, "0");}\\
\detokenize{if (atoi(schedule) > MAX_INDEX ||}\\
\hspace*{1.4em}\detokenize{atoi(schedule) < 0)}\\
\hspace*{1.4em}\detokenize{schedule = "0";}\\
\detokenize{start.sch_index = atoi(schedule);}
\end{tabular}
}
\end{minipage}
&
\textbf{Overlooking taint overwrites.}
The tainted value is reset to a safe value when it is out of range,
but the original unconstrained value is still propagated.
&
\begin{minipage}[t]{\linewidth}
{\ttfamily\tiny
\begin{tabular}{@{}l@{}}
\detokenize{(declare-const schedule_after Int)}\\
\detokenize{(assert (>= schedule_after 0))}\\
\detokenize{(assert (<= schedule_after MAX_INDEX))}\\
\detokenize{(assert (or}\\
\hspace*{1.0em}\detokenize{(< schedule_after 0)}\\
\hspace*{1.0em}\detokenize{(> schedule_after MAX_INDEX)))}
\end{tabular}
}
\end{minipage}
\\

T5 & FP &
\begin{minipage}[t]{\linewidth}
{\ttfamily\tiny
\begin{tabular}{@{}l@{}}
\detokenize{char name[32] = {0};}\\
\detokenize{char mac[18] = {0};}\\
\detokenize{strlcpy(name, get_json(root, "CName"), sizeof(name));}\\
\detokenize{strlcpy(mac, get_json(root, "mac"), sizeof(mac));}\\
\detokenize{snprintf(buf, sizeof(buf), pattern, name, mac);}
\end{tabular}
}
\end{minipage}
&
\textbf{Overlooking length constraints.}
Bounded buffers and safe-copy limits make the overflow infeasible,
but the report ignores these constraints.
&
\begin{minipage}[t]{\linewidth}
{\ttfamily\tiny
\begin{tabular}{@{}l@{}}
\detokenize{(declare-const name_len Int)}\\
\detokenize{(declare-const mac_len Int)}\\
\detokenize{(declare-const output_len Int)}\\
\detokenize{(declare-const BUF_SIZE Int)}\\
\detokenize{(assert (>= name_len 0))}\\
\detokenize{(assert (<= name_len 31))}\\
\detokenize{(assert (>= mac_len 0))}\\
\detokenize{(assert (<= mac_len 17))}\\
\detokenize{(assert (<= output_len}\\
\hspace*{1.0em}\detokenize{(- BUF_SIZE 1)))}\\
\detokenize{(assert (>= output_len BUF_SIZE))}
\end{tabular}
}
\end{minipage}
\\

\rowcolor{gray!8}
T6 & Dup &
\begin{minipage}[t]{\linewidth}
{\ttfamily\tiny
\begin{tabular}{@{}l@{}}
\detokenize{NetworkToolsNetstat(...):}\\
\hspace*{1.4em}\detokenize{method = get_param(post, "cmdMethod");}\\
\hspace*{1.4em}\detokenize{system(cmd);}\\
\detokenize{NetworkToolsAnalysis(...):}\\
\hspace*{1.4em}\detokenize{method = get_param(post, "cmdMethod");}\\
\hspace*{1.4em}\detokenize{system(cmd);}
\end{tabular}
}
\end{minipage}
&
\textbf{Duplicate reports.}
The same vulnerability is reported multiple times due to
insufficient sink deduplication or path merging.
&
\begin{minipage}[t]{\linewidth}
\centering
\vspace{0.7em}
\textit{N/A}
\end{minipage}
\\

\bottomrule
\end{tabular}
\end{table*}

\end{document}